\pdfoutput=1
\documentclass[a4paper,UKenglish,thm-restate,pdfa]{lipics-v2021-modified}

\usepackage{mathtools}
\hideLIPIcs

\title{Relativization Barrier for the Q versus Q'   Question,  whether the  P-Separability of all Disjoint coNP Pairs implies TFNP = FP}
\titlerunning{Relativization Barrier for the Q versus Q' Question}

\author{Fabian Egidy}{Julius-Maximilians-Universität Würzburg, Germany}{fabian.egidy@uni-wuerzburg.de}{https://orcid.org/0000-0001-8370-9717}{supported by the German Academic Scholarship Foundation.}
\author{Christian Glaßer}{Julius-Maximilians-Universität Würzburg, Germany}{christian.glasser@uni-wuerzburg.de}{}{}
\author{Linus Pleyer}{Julius-Maximilians-Universität Würzburg, Germany}{linus.pleyer@stud-mail.uni-wuerzburg.de}{}{}
\authorrunning{F. Egidy, C. Glaßer and L. Pleyer }
\Copyright{Fabian Egidy and Christian Glaßer and Linus Pleyer}
\ccsdesc{Theory of computation}
\keywords{Computational Complexity}
\nolinenumbers

\def\P{\ensuremath{\mathrm{P}}}
\def\NP{\ensuremath{\mathrm{NP}}}

\def\FP{\ensuremath{\mathrm{FP}}}

\def\FQP{\ensuremath{\mathrm{FQP}}}

\def\coNP{\ensuremath{\mathrm{coNP}}}

\def\TFNP{\ensuremath{\mathrm{TFNP}}}

\def\NPbV{\ensuremath{\mathrm{NPbV}}}

\def\NPkV{\ensuremath{\mathrm{NP}k\mathrm{V}}}

\def\TFNP{\ensuremath{\mathrm{TFNP}}}

\def\hQ{\ensuremath{\mathsf{Q}}}
\def\hQp{\ensuremath{\mathsf{Q}'}}

\def\N{\ensuremath{\mathrm{\mathbb{N}}}}

\DeclareMathOperator{\dom}{dom}
\DeclareMathOperator{\ran}{ran}

\def\sqsubsetneq{\mathrel{\sqsubseteq\kern-0.92em\raise-0.15em\hbox{\rotatebox{313}{\scalebox{1.1}[0.75]{\(\shortmid\)}}}\scalebox{0.3}[1]{\ }}}
\def\sqsupsetneq{\mathrel{\sqsupseteq\kern-0.92em\raise-0.15em\hbox{\rotatebox{313}{\scalebox{1.1}[0.75]{\(\shortmid\)}}}\scalebox{0.3}[1]{\ }}}
\newcommand{\card}[1]{\##1}

\newcommand{\xTrueThenElse}[2]{\if\x1{#1}\else{#2}\fi}

\usepackage{xargs}                      
\usepackage[pdftex,dvipsnames]{xcolor}  
\usepackage[colorinlistoftodos,prependcaption,textsize=tiny]{todonotes}
\newcommandx{\unsure}[2][1=]{\todo[linecolor=red,backgroundcolor=red!25,bordercolor=red,#1]{#2}}
\newcommandx{\change}[2][1=]{\todo[linecolor=blue,backgroundcolor=blue!25,bordercolor=blue,#1]{#2}}
\newcommandx{\intp}[2][1=]{\todo[disable,linecolor=black,backgroundcolor=yellow!25,bordercolor=black,#1]{#2}}
\newcommandx{\info}[2][1=]{\todo[linecolor=OliveGreen,backgroundcolor=OliveGreen!25,bordercolor=OliveGreen,#1]{#2}}
\newcommandx{\improvement}[2][1=]{\todo[linecolor=Plum,backgroundcolor=Plum!25,bordercolor=Plum,#1]{#2}}
\newcommandx{\thiswillnotshow}[2][1=]{\todo[disable,#1]{#2}}

\newcommand{\s}[2]{\ensuremath{\overset{#1}{#2}}}
\def\code{\ensuremath{\mathrm{code}}}
\DeclareMathOperator*{\lexmin}{lexmin}

\renewcommand{\card}[1]{\ensuremath{\mathrm{card}(#1)}}
\newcommand{\Card}[1]{\ensuremath{\mathrm{card}\left(#1\right)}}
\def\neighb{\ensuremath{\mathrm{Adj}}}

\DeclarePairedDelimiter\set{\{}{\}}
\DeclarePairedDelimiter\abs{\lvert}{\rvert}

\def\Oh{\ensuremath{\mathcal{O}}}
\def\oh{\ensuremath{{\scriptstyle{\mathcal{O}}}}}

\usepackage{aligned-overset}

\usepackage{color}
\definecolor{light-gray}{gray}{0.7}
\begin{document}
\maketitle
\begin{abstract}
  We answer an open question regarding TFNP.
  It concerns the following hypothesis:
  \begin{description}
  \item[\hQ{}:] All total \NP{} search problems (\TFNP{}) can be solved in polynomial time.
  \item[\hQp{}:] All problems in \TFNP{} allow to compute the first bit of a solution in polynomial time.
  \end{description}
  We construct an oracle, relative to which \hQp{} and $\neg \hQ{}$.
  This answers questions by Fortnow and Rogers \cite{fr94} and
  Fenner et al.~\cite{ffnr96} asking whether the equivalence
  of \hQ{} and \hQp{} faces the relativization barrier.

  Our construction separates \hQ{} from \hQp{} in a stronger way:
  \begin{itemize}
  \item All problems in \TFNP{} allow to compute $\Oh(1)$ bits of a solution in polynomial time.
  \item \TFNP{} contains problems that do not allow to compute $\log^2{n}$ bits of a solution in polynomial time.
  \end{itemize}
  This reveals the limits of a binary search technique by Fenner et al.~\cite{ffnr96}, which shows that $\NPbV_t \subseteq_c \FP$ if and only if $\NPkV_t  \subseteq_c \FP$ for all $k\in \N$.
\end{abstract}

\section{Introduction}
Megiddo und Papadimitriou \cite{mp91} introduced TFNP, the class of total functions from NP.
Over the past decades, this class has been the subject of intensive study and now plays a central role in modern complexity theory with important connections to cryptography, game theory, and others.
Fortnow and Rogers \cite{fr94} and Fenner et al.~\cite{ffnr96} studied the question of whether the following hypotheses on TFNP are equivalent.
\begin{itemize}
    \item[] $\hQ$: All problems in TFNP can be solved in polynomial time.
    \item[] $\hQp$: All problems in TFNP allow to compute the first bit of a solution in polynomial time.
\end{itemize}
 
For both hypotheses, a variety of characterizations from different fields are known \cite{fr94,ffnr96}.
For example, $\mathrm{Q'}$ is equivalent to the hypothesis that all disjoint $\mathrm{coNP}$ pairs are $\mathrm{P}$-separable.
Moreover, Fenner et al.~\cite{ffnr96} develop a specific binary search technique respecting the totality promise of TFNP problems.
It allows to show that $\mathrm{Q}$ and $\mathrm{Q'}$ are equivalent when restricting to problems in TFNP that promise to have at most a constant number of solutions.
They state as an open problem to prove that $\mathrm{Q}$ and $\mathrm{Q'}$ are equivalent or to find an oracle where the equivalence fails.
We solve this by constructing the desired oracle.
 
In particular, since we achieve the separation with a search space of only quasi-polynomial size, the oracle has the following stronger properties:
\begin{enumerate}
    \item The separation of $\mathrm{Q}$ and $\mathrm{Q'}$ holds even when restricting to problems in TFNP whose search space is quasi-polynomially-bounded.
    \item TFNP contains problems that do not allow to compute $\log^2 n$ bits of a solution in polynomial time.
\end{enumerate}
 
This technical report presents preliminary results, whose presentation will be improved in the next revision.

\section{Preliminaries}\label{sec:Prelim}
\subparagraph*{Words and sets.}

Throughout this paper, we will work with the alphabet $\Sigma= \set*{0,1}$ and denote the set of finite words over $\Sigma$ with $\Sigma^{*}$.
For a word $w\in \Sigma^{*}$, we denote its length as $\abs*{w}$.
To avoid confusion with the cardinality of a set, we denote the latter with $\card{\cdot}$.
For $n\in \N$ and a relation $\circ \in \set*{<, \leq, \geq , >}$, we further define $\Sigma^{\mathrel{\circ} n} \coloneqq \set*{w \in \Sigma^{*} \mid \abs*{w} \mathrel{\circ} n}$.

For $w\in \Sigma^{*}$ and $0 \leq i < \abs*{w}$ we denote the $i$th symbol of $w$ as $w(i)$, i.e.
$w = w(0)\dots w(\abs*{w} - 1)$.
Note that this notation allows us to view words as partial functions $\N \to \Sigma$.
We will thus also use notation for partial functions from \ref{sec:functions} on words when suitable.

Let $w,v \in \Sigma^{*}$ with $\abs*{v} \leq \abs*{w}$.
We call $v$ a prefix of $w$, if $v(i) = w(i)$ for all $0 \leq i < \abs*{v}$.
If so, we also write $v \sqsubseteq w$ and $w \sqsupseteq v$.
If additionally $v \neq w$, we write $v \sqsubsetneq w$ and $w \sqsupsetneq v$.

We will sometimes mix the notation for words and integers.
For this, use the polynomial time computable and invertible bijection $\Sigma^{*} \to \N$ with
\begin{equation}
  \label{eq:1}
  w \mapsto \sum_{i=0}^{\abs*{w} - 1} (w(i) + 1) \cdot 2^i.
\end{equation}
This is a variant of the dyadic representation.
The length $\abs*{n}$ of an $n\in \N$ is thereby defined as the length of its representation in $\Sigma^{*}$.

\subparagraph*{Functions.}\label{sec:functions}
The domain of a function is denoted as $\dom(f)$, the range as $\ran(f)$.
We say that two functions $f$ and $f'$ agree on $C \subseteq \dom(f) \cap \dom(f')$, if $f(x) = f'(x)$ for all $x \in C$.
If they even agree on $\dom(f) \cap \dom(f')$, we just say that they agree.
A function $f'$ is an extension of a function $f$ (or conversely $f$ is a restriction of $f'$), denoted by $f \sqsubseteq f'$ or $f' \sqsupseteq f$, if they agree on $\dom(f)$.
If $f$ and $f'$ agree, we define $f \cup f'$ as an extension where $(f \cup f')(x) = f(x)$ for $x \in \dom(f)$ and $(f \cup f')(x) = f'(x)$ for $x \in \dom(f')$.
For $x \notin \dom(f)$ we write $f(x) = \bot$ and we denote the nowhere defined function with its graph $\emptyset$.
\begin{definition}\label{def:pairing-function}
  Throughout this paper, we use a standard polynomial-time computable pairing function $\left\langle \cdot , \cdot \right\rangle \colon \Sigma^{*} \times \Sigma^{*} \to \Sigma^{*}$ where $\abs*{\langle a, b \rangle} = 2 (\abs*{a} + \abs*{b} + 3)$. Such a function exists by duplicating symbols and adding $10$ as a delimiter.
\end{definition}

For multivalued functions, we use the notation of \cite{sel94}.
Let $f, g \colon \Sigma^{*} \to \Sigma^{*}$ be two partial multivalued functions and let $\mathcal{F}, \mathcal{G}$ be sets of partial multivalued functions of the same form.
For $x, y \in \Sigma^{*}$ we write $f(x) \mapsto y$ if $y$ is an output of $f$ on input $x$, and we identify $f$ with its graph $G_f \coloneqq \set*{(x,y) \in A \times B \mid f(x) \mapsto y}$.
We define $\dom(f) \coloneqq \set*{x \in \Sigma^{*} \mid y \in \Sigma^{*} \colon f(x) \mapsto y}$.
If $\dom(f) = \dom(g)$, and if $g(x) \mapsto y$ implies $f(x) \mapsto y$ for all $x \in \dom(g)$, we call $g$ a \emph{refinement of $f$}.
We write $f \in_c \mathcal{G}$ if there exists a $\tilde{g} \in \mathcal{G}$ s.t.\ $\tilde{g}$ is a refinement of $f$.
For two sets $\mathcal{F,G}$ of multivalued functions, we write $\mathcal{F} \subseteq_c \mathcal{G}$, if $\tilde{f} \in_c \mathcal{G}$ for every $\tilde{f} \in \mathcal{F}$.

\subparagraph*{Oracle Machines.}
We use standard Turing machines and Turing transducers as in \cite{sel94} in the deterministic and the non-deterministic variant, and we relativize them as described in \cite{rst84}.
Note that a relativized Turing machine or transducer is defined for all oracles.
When we mean a machine or transducer $M$ without a specific underlying oracle, we may omit mentioning an oracle.
Otherwise we denote the access to a specific oracle $O$ in the superscript as $M^O$.
Given an input $x \in \Sigma^{*}$, we call $M^O(x)$ a \emph{computation}.
If $M$ is non-deterministic, we encode specific paths of the computation $M^O(x)$ as the used non-deterministic bits and denote the set of words queried on path $p$ as $Q_p(M^O(x))$.
Otherwise $M$ is deterministic and we just write $Q(M^O(x))$ for the set of words queried by $M^O(x)$.
For a transducer $F$, we also write $F^O$ to denote the function computed by $F^O$.
Where necessary, we clarify that $F^O(x)$ is a computation and not just the output.

\begin{definition}\label{def:time-bounds}
  For $k\in \N$ define the polynomial $p_k \colon \N \to \N$ with $n \mapsto n^k + k$.
\end{definition}

Let $\{N_i\}_{i \in \N^+}$ be a standard enumeration of non-deterministic polynomial time oracle Turing machines, where each computation path of $N_i^O(x)$ can run for at most $p_i(\abs*{x})$ steps for any oracle $O$ and $x\in \Sigma^{*}$.
Let $\{F_i\}_{i \in \N^+}$ be an enumeration of polynomial time oracle Turing transducers, also called $\FP$-machines, where the computation $F_i^O(x)$  can run for at most $p_i(\abs*{x})$ steps for any oracle $O$ and $x\in \Sigma^{*}$.
For technical reasons, we assume that the \FP-machines are length-respecting, i.e.\ $\abs*{F_i^O(x)} = \abs*{x}$ for any oracle $O$ and any input $x \in \Sigma^{*}$, and that
\begin{equation}
  \label{eq:transducer-queries-output}
  F_i^O(x) \in Q(F_i^O(x)).
\end{equation}
Note that both can be realized by wrapping arbitrary polynomial-time transducers with a guardian that first simulates the computation, checks the output length, and then queries the oracle for the output.

A word $w \in \Sigma ^*$ can be interpreted as a set $\{n \in \N \mid w(n) = 1\}$ and subsequently as a partial oracle.
This ensures that despite $w(v) = \bot$ for a $v \geq \abs*{w}$, any machine that queries $w$ for $v$ would get a defined answer $v \notin w$.
However, this answer may change for an extension of $w$.
A computation $F_i^w(x)$ is called definite, if $Q(F_i^w(x)) \subseteq \dom(w)$, i.e.\ $w$ has been defined for all queries of $F_i^w(x)$.
Similarly we call $N_i^w(x)$ definite, if $Q_p(N_i^w(x)) \subseteq \dom(w)$ for all paths $p$ of $N_i^w(x)$.
This means that $F_i^w(x)$ or $N_i^w(x)$ are definite if $w$ is defined for all words of length at most $p_i(\abs*{x})$, and thus if $\abs*{\abs*{w}} > p_i(\abs*{x})$, due to the time bound on $F_i$ and $N_i$.
The latter condition follows as $\abs*{w}$ denotes the first undefined word of $w$ and the length of the word $\abs*{w}$ (i.e., $\abs*{\abs*{w}}$) has to be greater than $p_i(\abs*{x})$.
If $F_i^w(x)$ is definite, we have $F_i^w(x) = F_i^{w'}(x)$ for all $w' \sqsupseteq w$ . 

\begin{definition}\label{def:alpha-beta}
  Let $w$ be a (partial) oracle. We define
  \begin{itemize}
  \item $\alpha^w \colon \N^+ \times \Sigma^{*} \to \mathcal{P}(\Sigma^{*})$ with $(i, v) \mapsto \set*{p\in \Sigma^{*} \mid p \text{ is an accepting path of } N^w_i(v)}$, and
  \item $\beta^w \colon \N^+ \times \Sigma^{*} \to \mathcal{P}(\Sigma)$ with  $(i, v) \mapsto \set*{b\in \Sigma \mid \exists a \in \alpha^w(i,v) \colon b \sqsubseteq a}$.
  \end{itemize}
\end{definition}
\begin{observation}\label{obs:oracle-questions-deterministic}
  Let $w$ be a partial oracle and $F_i^w(x)$ definite for $i \in \N$ and $x\in \N$.
  For any oracle $w'$ that agrees with $w$ on $Q(F_i^w(x))$ must hold that $F_i^w(x) = F_i^{w'}(x)$.
  \smallskip\\
  {(Meaning: $F_i$ cannot distinguish between $w$ and $w'$.)}
\end{observation}
\begin{observation}\label{obs:oracle-questions-nondeterministic}
  Let $w$ be a partial oracle, $N_i^w(x)$ definite for $i \in \N$ and $x\in \N$, and $p \in \alpha^w(i,x)$.
  For any oracle $w'$ that agrees with $w$ on $Q_p(N_i^w(x))$ must hold that $p \in \alpha^{w'}(i,x)$.
  \smallskip\\
  {(Meaning: $p$ cannot distinguish between $w$ and $w'$ and is thus still accepting relative to $w'$.)}
\end{observation}

\subparagraph*{Complexity classes.}
$\FP$, $\P$, and $\NP$ denote standard complexity classes \cite{pap81}. \FQP{} is the set of functions computable by a deterministic Turing transducer in quasi-polynomial time. \TFNP{} and reductions for search problems are defined as in \cite{mp91}. Analogously to \TFNP{}, we define $\TFNP' \subseteq \TFNP$ as the set of total multivalued functions $f\colon \Sigma^{*} \to \Sigma^{*}$ with graph $R_f \in \P$ where there exists a polylogarithmic function $l$ such that $\abs*{y} \leq l(\abs*{x})$ for all $f(x) \mapsto y$. $\TFNP'$ can be understood as \TFNP-functions that only require polylogarithmic non-deterministic bits. We relativize all mentioned complexity classes by giving machines and transducers mentioned in their definitions access to some oracle. We denote the access to this oracle in the superscript and write $\P^O$, $\NP^O$, $\FP^O$, $\dots$.

\begin{claim}
  $\TFNP' \subseteq_c \FQP{}$.
\end{claim}
\begin{claimproof}
  Let $R \in \TFNP'$.
  Then there exists a $l \in \Oh(\log^{c}(n))$ for some $c\in \N$ s.t.\ $y \in \Sigma^{\leq l(\abs*{x})}$ for any $(x,y) \in R$.
  Given $x \in \Sigma^{*}$, an \FQP{}-machine can therefore exhaustively search through all words $y \in \Sigma^{\leq l(\abs*{x})}$ and verify in polynomial time whether $(x,y) \in R$.
  This transducer computes a function $f \subseteq_c R$.
\end{claimproof}

\subparagraph*{Stages.}
\begin{definition}\label{def:stages}
  We define the following:
  \begin{itemize}
  \item $s_i \coloneqq 2^{2^i}$
  \item $S = \left\{s_i \mid i \in \N\right\}$
  \item $d_i \coloneqq s_i + 1$
  \item $D = \left\{d_i \mid i \in \N \right\}$
  \end{itemize}
\end{definition}

\begin{claim}\label{obs:stages}
  \begin{enumerate}[S1.]
  \item\label{S1} $s_i^2 = s_{i+1}$.
  \item\label{S2} $d_i < s_{i+1}$.
  \item\label{S3} $S$ and $D$ are disjoint.
  \end{enumerate}
\end{claim}
\begin{claimproof}
  To S\ref{S1}: $s_i^2 = \left( 2^{2^i} \right)^2 = 2^{2^i \cdot 2} = 2^{2^{i+1}} = s_{i+1}$.
  \medskip
  \\
  To S\ref{S2}: From $s_i \geq 2$ we obtain
  \begin{equation*}
    s_{i+1} \overset{\text{S\ref{S1}}}= s_i^2 \geq 2 \cdot s_i \geq s_i + s_i > s_i + 1 = d_i.
  \end{equation*}
  To S\ref{S3}: This follows immediately from $S \subseteq 2\N$ and $D \subseteq 2\N + 1$.
\end{claimproof}

\begin{claim}\label{claim:exp-larger-than-lin}
  For all $k\in \N$ it holds that $2^k \geq k$.
\end{claim}
\begin{claimproof}
  For $k = 0$ we get $2^{0} = 1 \geq 0$.
  For $k = 1$ we get $2^{1} = 2 \geq 1$.
  Now assume the statement holds for a $k \geq 1$.
  \begin{equation*}
    2^{k+1} = 2 \cdot 2^{k} \overset{\text{IH}}\geq 2k \geq k + 1.
  \end{equation*}
\end{claimproof}

\begin{claim}\label{claim:constant-depth-standard-extensions}
  For all $j, i \in \N$ it holds that $p_j(d_i) < s_{i + \lceil \log{j} \rceil + 2}$.
  \smallskip\\
  {(Meaning: The number of stages relevant for diagonalization depend on the machine $F_j$, but not on the size of the input.)}
\end{claim}
\begin{claimproof}
  \begin{equation}
    \label{eq:bound-on-si-plus-log}
    s_{i + \lceil \log{j} \rceil + 2} \geq 2^{2^{i + \log{j} + 2}} = 2^{2^{i+1} \cdot 2j} = \left(2^{2^{i+1}}\right)^{2j}.
  \end{equation}
  For $n\geq 2$ it holds that $n+n = 2n \leq n \cdot n$.
  Since $2^{2^{i+1}} \geq 4$, we can insert this into equation (\ref{eq:bound-on-si-plus-log}) to get
  \begin{equation*}
    s_{i + \lceil \log{2j} \rceil + 2} \geq \left(2^{2^{i+1}}\right)^j + \left(2^{2^{i+1}}\right)^j \overset{\text{Claim~\ref{claim:exp-larger-than-lin}}}\geq \left(2^{2^{i+1}}\right)^j + j = p_j(s_{i+1}) \overset{\text{S\ref{S2}}}> p_j(d_i).
  \end{equation*}
\end{claimproof}

\begin{claim}\label{claim:constructing-sk}
  For any $x \in \Sigma^{*}$, we can compute the smallest $s\in S$ with $\abs*{x} \leq s$ in $\Oh(\abs*{x})$ time.
\end{claim}
\begin{claimproof}
  By S\ref{S1} we can use iterative squaring to enumerate $S$ in an ascending way.
  \begin{lstlisting}[
    caption={s($x$)}
    ,label=lst:computing-next-s
    ,mathescape=true
    ,backgroundcolor=\color{white}
    ,numbers=left
    ,abovecaptionskip=-\medskipamount
    ,escapechar=?
    ]
$s \gets 2$  // $s = s_0$
while $s < \abs*{x}$ do:
  $s \gets s^2$  // $s_i \to s_{i+1}$
return $s$
  \end{lstlisting}
  Let the output be $s_k \in S$, i.e.\ the algorithm stops after $k$ iterations.
  The loop condition yields $s_{\hat{k}} < \abs*{x}$ for every $\hat{k} < k$ and $s_k \geq \abs*{x}$.
  Hence $s_k$ is the smallest $s\in S$ with $\abs*{x} \leq s$.

  To compute $\abs*{x}$ and to perform the comparison $\abs*{s_k} \geq \abs*{x}$, an algorithm needs $\Oh(\abs*{x})$ time.
  During each iteration the loop condition can be checked in $\Oh(s)$ time, while squaring also $s$ takes $\Oh(s)$ time.
  We thus obtain an upper bound of $\Oh(s_{\hat{k}-1})$ for all steps of iteration $\hat{k}$, and a combined bound of
  \begin{equation*}
    \sum_{i=0}^{k-1} s_i = \sum_{i=0}^{k-1} 2^{2^i} \leq \sum_{i=0}^{2^{k-1}} 2^i = 2^{2^{k-1} + 1} - 1 = 2 \cdot s_{k-1} - 1.
  \end{equation*}
  Since $\abs*{x} > s_{k-1}$, the statement follows.
\end{claimproof}

\subparagraph*{Codewords.}
To achieve \hQp{} relative to our oracle, we encode facts of the form $b \in \beta(i, v)$ for suitable bits $b$.
For this we use a codeword $\code(i,v)$ in the following way: If $\code(i,v)$ is in the oracle, then $1 \in \beta(i,v)$, otherwise $0 \in \beta(i,v)$.
The main idea is to represent the computation of $N_i(v)$ by a codeword $\code(i,v)$.
We will ensure during the construction, that we only place $\code(i,v)$ in the oracle if $1 \in \beta(i,v)$; and similarly we only exclude $\code(i,v)$ if $0 \in \beta(i,v)$.
Note that we prioritize diagonalization against $F_i$ over encoding the facts for $N_j$ if $i \leq j$, and thus we delay encoding for machine $N_j$ until this goal has been achieved.

\begin{definition}\label{def:codewords}
  For $i \in \N^{+}$ and $v \in \Sigma^{*}$, we define
  \begin{equation*}
    \code(i,v) \coloneqq \left\langle i, v \right\rangle 1 0^{2p_i(\abs*{v}) + m},
  \end{equation*}
  where $m = \min \set*{n \in \N \mid \abs*{\left\langle i, x \right\rangle} + 2p_i(\abs*{v}) + 1 + n \in S}$.
  We call
  \begin{equation*}
    C \coloneqq \set*{\code(j, v) \mid j \in \N^+ \land v \in \Sigma^{*}}
  \end{equation*}
  the set of codewords and
  \begin{equation*}
    C_j \coloneqq \set*{\code(j, v) \mid v \in \Sigma^{*}}
  \end{equation*}
  the set of codewords for machine $j$.
\end{definition}
Whenever there is no ambiguity, we can identify a computation $N_j(x)$ with its codeword $\code(j,x)$ and write $\alpha^w(\code(j,x)) \coloneqq \alpha^w(j, x)$, $\beta^w(\code(j, x)) \coloneqq \beta^w(j, x)$, and $Q_p^w(\code(j,x)) \coloneqq Q_p(N^w_j(x))$.

\begin{observation}
  \code{} is injective and total.
\end{observation}

\begin{observation}\label{obs:codeword-length}
  By definition it holds that $\abs*{\code(i, v)} \in S$.
\end{observation}

\begin{observation}\label{obs:codewords-longer-than-time-bound}
  Let $i\in \N^+$ and $x \in \Sigma^{*}$ be given.
  Then $p_i(\abs*{x}) < \abs*{\code(i, x)}$.
\end{observation}

\begin{claim}\label{claim:codeword-polytime-computable}
  For fixed $i \in \N^+$, $\code_i(x) \colon \Sigma^{*} \to \Sigma^{*}$ with $x \mapsto \code(i,x)$ is polynomial-time computable.
\end{claim}
\begin{claimproof}
  Since $p_i$ is time-constructible and $\left\langle \cdot , \cdot\right\rangle$ is polynomial-time computable, we can produce the string $u = \left\langle i, x \right\rangle 1 0^{2p_i(\abs*{x})}$ in time polynomial in $\abs*{x}$.
  By Claim~\ref{claim:constructing-sk} we can find the smallest $s\in S$ with $\abs*{u} \leq s$ in time $\Oh(\abs*{u})$.
  By comparing $s$ and $\abs*{u}$, we can then directly compute $m \coloneqq s - \abs*{u}$ to produce $\code_i(v) = u0^m$.
  Since S\ref{S1} yields $s \leq \abs*{u}^2$, this is again possible in time polynomial in $\abs*{u}$.
\end{claimproof}

\begin{claim}\label{claim:codewords-depend-on-shorter}
  Let $i\in \N^+$ and $u \in \Sigma^{*}$ be given.
  For any partial oracle $w$ with $\dom(w) \supseteq \Sigma^{<\abs*{\code(i,u)}}$, $N^w_i(u)$ is definite.
\end{claim}
\begin{claimproof}
  $N^w_i(u)$ runs in $p_i(\abs*{u})$ time, and thus can query the oracle only for words of at most that length.
  Since by Observation~\ref{obs:codewords-longer-than-time-bound} it holds that $\abs*{\code(i,u)} > p_i(\abs*{u})$, the claim follows.
\end{claimproof}

\begin{observation}\label{obs:accepting-paths-depend-on-shorter}
  Let $w, w'$ be partial oracles that agree on $\Sigma^{<s_i}$ for some $i \in \N$.
  Let $v \in C$ be a codeword with $\abs*{v} = s_i$.
  Due to Claim~\ref{claim:codewords-depend-on-shorter} and Observation~\ref{obs:oracle-questions-nondeterministic}, it holds that $\alpha^w(v) = \alpha^{w'}(v)$ and $\beta^w(v) = \beta^{w'}(v)$.
\end{observation}

\subparagraph*{Valid and safe triples}
\begin{definition}\label{def:searchspace}
  Let $l\colon \N\to \N$ with $l(n) \coloneqq \min \set*{n, \lceil \log{n} \rceil^2}$.
  For $d \in D$ we define $\mathcal{S}_d \coloneqq \set*{u 0^m \in \Sigma^d \mid \abs*{u} = l(d), m = d - l(d)} \subseteq \Sigma^d$ as a search space.
\end{definition}

\begin{observation}\label{obs:searchspace-not-empty}
  $\card{\mathcal{S}_d} \geq 3$ for all $d\in D$.
\end{observation}

\begin{observation}\label{obs:searchspace-quasipoly-asymptotically}
  There is a $m\in \N$ s.t.\ $\card{\mathcal{S}_{d_{\hat{m}}}} = \lceil \log{d_{\hat{m}}} \rceil^2$ for all $\hat{m} \geq m$.
  This follows from $\lceil \log{n} \rceil^2 \in \oh(n)$.
\end{observation}

\begin{definition}\label{def:valid}
  Let $w$ be a partial oracle and $\varrho, \Delta \colon \N^+ \to D$.
  We call the triple $(w, \varrho, \Delta)$ \emph{valid}, if
  \begin{enumerate}[V1]
  \item\label{V1} For every $v \in \dom(w)$ at least one of the following statements holds.
    \begin{enumerate}[a.]
    \item\label{H1} $v \notin C$.
      \smallskip
      \\
      {(Meaning: No constraint for non-codewords.)}
    \item\label{H2} $v = \code(j, u)$ and $j \notin \dom(\varrho)$.
      \smallskip
      \\
      {(Meaning: Codewords $\notin \dom(\varrho)$ can be encoded arbitrarily.)}
    \item\label{H3} $v = \code(j, u)$ and $\abs*{v} < \varrho(j)$.
      \smallskip
      \\
      {(Meaning: Sufficiently short codewords can be encoded arbitrarily.)}
    \item\label{H4} $v = \code(j, u)$ and $w(v) \in \beta^w(j,u)$.
      \smallskip
      \\
      {(Meaning: For the machines in $\dom(\varrho)$ the oracle answers correctly for sufficiently long codewords.)}
    \end{enumerate}
  \item\label{V2} For every $v \in \dom(w)$ with $w(v) = 1$ it holds that $\abs*{v} \in S \cup D$.
    \smallskip
    \\
    {(Meaning: The oracle is empty except for the stages.)}
  \item\label{V3} $\dom(w) = \Sigma^{\leq s}$ for some $s \in S$.
    \smallskip
    \\
    {(Meaning: The oracle is defined up to a stage suitable for diagonalization.)}
  \item\label{V4} For all $d \in D$ with $d < \abs*{\abs*{w}}$ it holds that
    \begin{equation*}
      \exists u \in \mathcal{S}_d \colon w(u) = 1.
    \end{equation*}
    {(Meaning: No search space remains empty.)}
  \item\label{V5} For every $i \in \dom(\Delta)$ it holds that
    \begin{enumerate}[a.]
    \item\label{V5-definite} $F^w_i(0^{\Delta(i)})$ is definite.
      \smallskip
      \\
      {(Meaning: V\ref{V5-diagonalized} continues to hold for all extensions of $w$.)}
    \item\label{V5-diagonalized} $w(F_i^w(0^{\Delta(i)})) = 0$.
      \smallskip
      \\
      {(Meaning: $w$ diagonalizes against $F_i$.)}
    \end{enumerate}
  \end{enumerate}
  Additionally we define $\mathcal{R}_{\varrho}$ as
  \begin{equation*}
    \mathcal{R}_{\varrho} \coloneqq \set*{u \in \Sigma^{*} \mid u = C_i \text{ for some } i\in \N^+ \text{ with } i \in \dom(\varrho)\text{ and } \abs*{u} \geq \varrho(i)}.
  \end{equation*}
  {(Meaning: For elements of $\mathcal{R}_{\varrho}$ the oracle must encode truthfully.)}
\end{definition}
We write $(w, \varrho, \Delta) \sqsubseteq (w', \varrho', \Delta')$ or $(w', \varrho', \Delta') \sqsupseteq (w, \varrho, \Delta)$ if $w \sqsubseteq w'$, $\varrho \subseteq \varrho'$, and $\Delta \subseteq \Delta'$.
In this case, we call $(w', \varrho', \Delta')$ an extension of $(w, \varrho, \Delta)$.
If $w' \supsetneq w$, we write $(w', \varrho', \Delta') \sqsupsetneq (w, \varrho, \Delta)$ and $(w, \varrho, \Delta) \sqsubsetneq (w', \varrho', \Delta')$.

\begin{observation}\label{obs:v2-v5-no-rho}
  Let $(w, \varrho, \Delta)$ be valid.
  Then conditions V\ref{V2}--\ref{V5} hold for $(w, \varrho^{*}, \Delta)$  with any $\varrho^{*} \colon \N^+ \to D$.
\end{observation}

\begin{observation}\label{obs:v1-v4-no-delta}
  Let $(w, \varrho, \Delta)$ be valid.
  Then conditions V\ref{V1}--\ref{V4} hold for $(w, \varrho, \Delta^{*})$ with any $\Delta^{*} \colon \N^+ \to D$.
\end{observation}

\begin{claim}\label{claim:v1-satisfy-once-hold-forever}
  Let $(w, \varrho, \Delta)$ be valid.
  Then for every $(w', \varrho, \Delta) \sqsupseteq (w, \varrho, \Delta)$ and $v\in \dom(w)$, at least one of V\ref{H1}--\ref{H4} must hold for $(w', \varrho, \Delta)$ and $v$.
\end{claim}
\begin{claimproof}
  Assume that we are given $(w', \varrho, \Delta)\sqsupseteq (w, \varrho, \Delta)$ and $v\in \dom(w)$ for which they fail.
  \medskip{}\\
  From $\neg$V\ref{H1}: $v \in C$ and hence V\ref{H1} fails for $(w, \varrho, \Delta)$ and $v$.
  Let $j \in \N^+$ and $u \in \Sigma^{*}$ with $v = \code(j, u)$ be given.
  \medskip{}\\
  From $\neg$V\ref{H2}: $j \in \dom(\varrho)$ and hence V\ref{H2} fails for $(w, \varrho, \Delta)$ and $v$.
  \medskip{}\\
  From $\neg$V\ref{H3}: $\abs*{v} \geq \varrho(j)$ and hence V\ref{H3} fails for $(w, \varrho, \Delta)$ and $v$.
  \medskip{}\\
  From $\neg$V\ref{H4}: $w'(v) \notin \beta^{w'}(v)$. Since $v \in \dom(w)$, $w$ and $w'$ agree on $\Sigma^{< \abs*{v}}$. By Observation~\ref{obs:accepting-paths-depend-on-shorter}, it holds that $\beta^w(v) = \beta^{w'}(v)$ and thus
  \begin{equation*}
    w(v) = w'(v) \notin \beta^{w'}(v) = \beta^w(v).
  \end{equation*}
  Hence V\ref{H4} fails for $(w, \varrho, \Delta)$ and $v$.
  \medskip{}\\
  Since none of V\ref{H1}--\ref{H4} hold for $(w, \varrho, \Delta)$ and $v$, $(w, \varrho, \Delta)$ cannot be valid.
  This contradicts the condition of the claim.
\end{claimproof}

\begin{claim}\label{claim:v5-holds-for-extension}
  Let V\ref{V5} be satisfied for $(w, \varrho, \Delta)$.
  Then V\ref{V5} holds for any $(w', \varrho, \Delta)\sqsupseteq (w, \varrho, \Delta)$.
\end{claim}
\begin{claimproof}
  Let a fixed $i \in \dom(\Delta)$ be given.
  We obtain that $F^w_i(0^{\Delta(i)})$ is definite from V\ref{V5-definite} for $(w, \varrho, \Delta)$ and $i$.
  Thus $Q(F^w_i(0^{\Delta(i)})) \subseteq \dom(w) \subseteq \dom(w')$ and $Q(F^{w'}_i(0^{\Delta(i)})) = Q(F^w_i(0^{\Delta(i)}))$ which proves V\ref{V5-definite} for $(w', \varrho, \Delta)$ and $i$.
  Towards V\ref{V5-diagonalized} we then get
  \begin{equation*}
    w'(F^{w'}_i(0^{\Delta(i)})) \overset{\text{Obs.~\ref{obs:oracle-questions-deterministic}}}= w'(F^w_i(0^{\Delta(i)})) \overset{F^w_i(0^{\Delta(i)}) \in \dom(w)}= w(F^w_i(0^{\Delta(i)})) \overset{\text{V\ref{V5-diagonalized}}}= 0.
  \end{equation*}
\end{claimproof}

\begin{observation}\label{obs:first-undefined-for-valid}
  $\abs*{\abs*{w}} \in D$ for any valid $(w, \varrho, \Delta)$.
  From V\ref{V3} we obtain $\dom(w) = \Sigma^{\leq s_i}$ for some $i \in \N$.
  \begin{align*}
    \Rightarrow & \abs*{w} = \card{\Sigma^{\leq s_i}} = 2^{s_i +1} - 1 \\
    \Rightarrow & \abs*{\abs*{w}} = s_i + 1 = d_i \in D,
  \end{align*}
  because we represent the number $2^{s_i + 1} - 1$ with the string $0^{s_i + 1}$.
\end{observation}

\begin{claim}\label{claim:base-triple-valid}
  $(w, \varrho, \Delta) = (0^{7}, \emptyset, \emptyset)$ is valid.
\end{claim}
\begin{claimproof}
  To V\ref{V1}: Since $\dom(\varrho) = \emptyset$, either V\ref{H1} or V\ref{H2} always hold.
  \medskip
  \\
  To V\ref{V2}: There is no $v\in \dom(w)$ s.t.\ $w(v) = 1$.
  \medskip
  \\
  To V\ref{V3}: $\dom(w) = \Sigma^{\leq s_0}$.
  \medskip
  \\
  To V\ref{V4}: There is no $d\in D$ with $d < d_0$.
  \medskip
  \\
  To V\ref{V5}: $\dom(\Delta)$ is empty.
\end{claimproof}

\begin{claim}\label{claim:valid-implies-existing-path}
  Let $(w, \varrho, \Delta)$ be valid.
  For all $\code(i,v) \in \mathcal{R}_{\varrho} \cap \dom(w)$, the set
  \begin{equation*}
    \set*{a \in \alpha^w(i,v) \mid a(0) = w(\code(i,v))}
  \end{equation*}
  is not empty.
\end{claim}
\begin{claimproof}
  For $u = \code(i,v) \in \mathcal{R}_{\varrho} \cap \dom(w)$, conditions V\ref{H1}--\ref{H3} cannot hold.
  It thus follows from condition V\ref{H4} that $w(\code(i,v)) \in \beta^w(i,v)$.
  Definition~\ref{def:alpha-beta} then ensures the existence of an $a \in \alpha^w(i,v)$ with $w(\code(i,v)) = a(0)$.
\end{claimproof}

\begin{definition}\label{def:safe}
  We call a valid $(w, \varrho, \Delta)$ \emph{safe} if for any valid $(w', \varrho, \Delta) \sqsupseteq (w, \varrho, \Delta)$ with $\dom(w') = \Sigma^{\leq s_i}$ for some $i \in \N$ and any $W \subseteq \Sigma^{d_i}$ with $W \cap \mathcal{S}_{d_i} \neq \emptyset$ there is a valid $(w'', \varrho, \Delta) \sqsupsetneq (w', \varrho, \Delta)$ with $\dom(w'') = \Sigma^{\leq s_{i+1}}$ and $w'' \cap \Sigma^{d_i} = W$.
  \smallskip
  \\
  {(Meaning: $(w, \varrho, \Delta)$ is not a dead end; we are guaranteed to find valid extensions.)}
\end{definition}

\begin{claim}\label{claim:base-triple-safe}
  $(0^7, \emptyset, \emptyset)$ is safe.
\end{claim}
\begin{claimproof}
  By Claim~\ref{claim:base-triple-valid} $(0^7, \emptyset, \emptyset)$ is valid.
  Let a valid extension $(w, \emptyset, \emptyset) \sqsupseteq (0^7, \emptyset, \emptyset)$ be given.
  By V\ref{V3} $\dom(w) = \Sigma^{\leq s_i}$ for some $i\in \N$.
  We now show how to extend $w$ to a $w'$ with $\dom(w') = \Sigma^{\leq s_{i+1}}$ for a given nonempty $W \subseteq \Sigma^{d_i}$.
  For this let $w'$ be defined via
  \begin{equation*}
    w'(u) =
    \begin{cases}
      w(u) & \text{if } u \in \dom(w)   \\
      1    & \text{if } u \in W \\
      0    & \text{otherwise}
    \end{cases}
  \end{equation*}
  for all $u \in \Sigma^{\leq s_{i+1}}$.
  Since $\dom(w) \cap \Sigma^{d_i} = \emptyset$, $w'(u)$ is defined by the last two cases for all $u\in \Sigma^{d_i}$ and therefore $w' \cap \Sigma^{d_i} = W$.
  We now prove that $(w', \emptyset, \emptyset)$ is valid.
  \medskip
  \\
  To V\ref{V1}: Since $\dom(\emptyset) = \emptyset$ either of V\ref{H1} or V\ref{H2} hold for arbitrary $u\in \Sigma^{\leq s_{i+1}}$.
  \medskip
  \\
  To V\ref{V2}: Let $u\in \Sigma^{\leq s_{i+1}}$ with $w'(u) = 1$.
  For $u \in \Sigma^{\leq s_i}$ we have $w'(u) = w(u)$, and since $(w, \emptyset, \emptyset)$ is valid, it holds that $\abs*{u} \in S \cup D$.
  Otherwise $u \in \Sigma^{> s_i}$, implying that $w'(u)$ was defined with the second case and thus $\abs*{u} = d_i \in D$.
  \medskip
  \\
  To V\ref{V3}: By definition of $w'$, we have $\dom(w') = \Sigma^{\leq s_{i+1}}$.
  \medskip
  \\
  To V\ref{V4}: For $d\in D$ with $d < d_i$, it holds that $w'(u) = w(u)$ for all $u \in \Sigma^d$.
  Because V\ref{V4} is satisfied for $(w, \varrho, \Delta)$, there must exist a $u\in \mathcal{S}_d \subseteq \dom(w)$ s.t.\ $1 = w(u) = w'(u)$.
  For $d \in D$ with $d \geq d_i$ and $d < d_{i+1}$, it follows that $d = d_i$ and hence by definition of $w'$ we have $w'(u) = 1$ if $u\in W$.
  The existence of such a $u$ then follows from $W \cap \mathcal{S}_{d_i} \neq \emptyset$.
  \medskip
  \\
  To V\ref{V5}: $\dom(\emptyset)$ is empty.
\end{claimproof}

\begin{claim}\label{claim:safe-extensions}
  For any safe $(w, \varrho, \Delta)$, every valid $(w', \varrho,\Delta) \sqsupseteq (w, \varrho,\Delta)$ is safe.
\end{claim}
\begin{claimproof}
  Let $(w'', \varrho, \Delta) \sqsupseteq (w', \varrho, \Delta)$ be valid and let $\dom(w'') = \Sigma^{\leq s_i}$ for some $i\in \N$ as guaranteed by V\ref{V3}.
  From transitivity we get $(w'', \varrho, \Delta) \sqsupseteq (w, \varrho, \Delta)$.
  Since the latter is safe, there must exist a valid extension $(w''', \varrho, \Delta) \sqsupsetneq (w'', \varrho, \Delta)$ with $\dom(w''') = \Sigma^{\leq s_{i+1}}$ and $w''' \cap \Sigma^{d_i} = W$ for any nonempty $W \subseteq \Sigma^{d_i}$ with $W \cap \mathcal{S}_{d_i} \neq \emptyset$; and hence $(w', \varrho, \Delta)$ is itself safe.
\end{claimproof}

\begin{claim}\label{claim:honest-modification-remains-valid}
  Let $(w, \varrho, \Delta)$ and $(w', \varrho, \Delta) \sqsupsetneq (w, \varrho, \Delta)$ be valid.
  By V\ref{V3} it holds that $\dom(w') = \Sigma^{\leq s_i}$ for some $i \in \N$.
  If, for a given $\hat{w}$ with $\dom(\hat{w}) = \dom(w')$, $\hat{w}$ and $w'$ agree on $\Sigma^{< s_i}$ and one of V\ref{H1}--\ref{H4} holds for all $v \in \Sigma^{s_i}$ with $\hat{w}(v) \neq w'(v)$, then $(\hat{w}, \varrho, \Delta)\sqsupsetneq (w, \varrho, \Delta)$ and $(\hat{w}, \varrho, \Delta)$ is valid.
\end{claim}
\begin{claimproof}
  From $w' \sqsupsetneq w$ and V\ref{V3} it follows that $\dom(w) = \Sigma^{\leq s_j} \subseteq \Sigma^{< s_i}$ for some $j < i$.
  As $w'$ and $\hat{w}$ agree on $\Sigma^{< s_i}$, it must then also hold that $\hat{w} \sqsupsetneq w$ and thus $(\hat{w}, \varrho, \Delta) \sqsupsetneq (w, \varrho, \Delta)$.
  \medskip
  \\
  To V\ref{V1}: Let $v \in \dom(\hat{w})$ be given.
  If $\hat{w}(v) \neq w'(v)$, one of V\ref{H1}--\ref{H4} holds for $(\hat{w}, \varrho, \Delta)$ and $v$ by assumption.
  Otherwise $\hat{w}(v) = w'(v)$ and one of V\ref{H1}--\ref{H4} holds holds for $(w', \varrho, \Delta)$ and $v$.
  V\ref{H1}--\ref{H3} are only dependent on $v$ and $\varrho$ and thus would hold for $(\hat{w}, \varrho, \Delta)$ as well.
  If V\ref{H4} holds, we obtain
  \begin{equation*}
    \hat{w}(v) = w'(v) \overset{\text{V\ref{H4}}}\in \beta^{w'}(v) \overset{\text{Obs.~\ref{obs:accepting-paths-depend-on-shorter}}}= \beta^{\hat{w}}(v)
  \end{equation*}
  and thus V\ref{H4} holds for $(\hat{w}, \varrho, \Delta)$ and $v$.
  \medskip
  \\
  To V\ref{V2}: Let $u\in \dom(\hat{w})$ with $\hat{w}(u) = 1$.
  If $\abs*{u} = s_i$, it holds that $\abs*{u} \in S$.
  Otherwise $\abs*{u} \in \Sigma^{< s_i}$ and hence $w'(u) = \hat{w}(u) = 1$.
  Because V\ref{V2} holds for $(w', \varrho, \Delta)$, we obtain $\abs*{u} \in S \cup D$.
  \medskip
  \\
  To V\ref{V3}: $\dom(\hat{w}) = \dom(w') = \Sigma^{\leq s_i}$.
  \medskip
  \\
  To V\ref{V4}: Let $d \in D$ with $d < \abs*{\abs*{\hat{w}}} \overset{\text{Obs.~\ref{obs:first-undefined-for-valid}}}= d_i$ be given.
  As V\ref{V4} holds for $(w', \varrho, \Delta)$, there exists a $u \in \mathcal{S}_d$ with $w'(u) = 1$.
  Because $S \cap D = \emptyset$, it holds that $d < d_i \implies d < s_i$ and hence $w'$ and $\hat{w}$ agree on $\mathcal{S}_d \subseteq \Sigma^{< s_i}$.
  Then $\hat{w}(u) = w'(u) = 1$.
  \medskip
  \\
  To V\ref{V5}: 
  Since V\ref{V5} is satisfied for $(w, \varrho, \Delta)$, we obtain from Claim~\ref{claim:v5-holds-for-extension} that V\ref{V5} also holds for $(\hat{w}, \varrho, \Delta)$.
\end{claimproof}

\begin{claim}\label{claim:when-in-doubt-code-0}
  Let $(w, \varrho, \Delta)$ be safe and $u \notin \dom(w)$.
  If $u \notin \mathcal{R}_{\varrho}$, there is a valid $(w', \varrho, \Delta) \sqsupsetneq (w, \varrho, \Delta)$ with $u \in \dom(w')$ and $w'(u) = 0$.
\end{claim}
\begin{claimproof}
  By V\ref{V3} $\dom(w) = \Sigma^{\leq s}$ for some $s \in S$.
  Because $u \notin \dom(w) = \Sigma^{\leq s}$, we obtain $s < \abs*{u}$.
  Let $k\in \N$ such that
  \begin{equation*}
    s_k < \abs*{u} \leq s_{k+1}.
  \end{equation*}
  Definition~\ref{def:safe} ensures the existence of $(\hat{w}, \varrho, \Delta) \sqsupseteq (w, \varrho, \Delta)$ with $\dom(\hat{w}) = \Sigma^{\leq s_k}$.
  By Observation~\ref{obs:searchspace-not-empty} there is a $v \in \mathcal{S}_{d_k} \setminus \set*{u}$.
  Since $(w,\varrho, \Delta)$ is safe and $(\hat{w}, \varrho, \Delta)$ valid, there is a valid $(\tilde{w}, \varrho, \Delta) \sqsupsetneq (\hat{w}, \varrho, \Delta)$ with $\dom(\tilde{w}) = \Sigma^{\leq s_{k+1}}$ and $\tilde{w} \cap \Sigma^{d_k} = W \coloneqq  \set*{v}$.
  Define $w'$ with $\dom(w') = \dom(\tilde{w})$ as
  \begin{equation*}
    w'(x) \coloneqq
    \begin{cases}
      0 & \text{if } \abs*{x} = s_{k+1} \land x \notin \mathcal{R}_{\varrho} \\
      \tilde{w}(x) & \text{otherwise}.
    \end{cases}
  \end{equation*}
  Let $x \in \dom(w')$ with $w'(x) \neq \tilde{w}(x)$.
  Then $w'(x)$ must be defined with the first case and thus $\abs*{x} = s_{k+1}$ and $x \notin \mathcal{R}_{\varrho}$.
  This already proves that $w'$ and $\tilde{w}$ agree on $\Sigma^{< s_{k+1}}$.
  Since $x \notin \mathcal{R}_{\varrho}$, one of V\ref{H1}--\ref{H3} holds for $(w', \varrho, \Delta)$ and $x$.
  Thus by Claim~\ref{claim:honest-modification-remains-valid}, $(w', \varrho, \Delta) \sqsupseteq (w, \varrho, \Delta)$ is valid.

  \begin{enumerate}[{Case }1:]
  \item $\abs*{u} \in D$ and therefore $\abs*{u} = d_k$.
    We have ensured that $u \notin W = \tilde{w} \cap \Sigma^{d_k} = w'\cap \Sigma^{d_k}$ and therefore $w'(u) = 0$.
  \item $\abs*{u} \notin S \cup D$.
    From V\ref{V2} for $(w', \varrho, \Delta)$, we obtain $w'(u) = 0$.
  \item $\abs*{u} \in S$ and therefore $\abs*{u} = s_{k+1}$.
    Because $u \notin \mathcal{R}_{\varrho}$, we defined $w'(u) = 0$.
  \end{enumerate}
\end{claimproof}

\begin{claim}\label{claim:delta-restriction-valid}
  Let $(w, \varrho, \Delta)$ be valid.
  Then $(w, \varrho, \Delta')$ is valid for every $\Delta' \subseteq \Delta$.
\end{claim}
\begin{claimproof}
  By Observation~\ref{obs:v1-v4-no-delta} it suffices to show that V\ref{V5} holds.
  From $\Delta' \subseteq \Delta$ it follows that $\dom(\Delta') \subseteq \dom(\Delta)$.
  For every $i \in \dom(\Delta') \subseteq \dom(\Delta)$ we then get that $w(F^w_i(0^{\Delta(i)})) = 0$ and $F^w_i(0^{\Delta(i)})$ is definite.
  Since $\Delta$ extends $\Delta'$, it must further hold that $\Delta'(i) = \Delta(i)$, and thus $w(F^w_i(0^{\Delta'(i)})) = 0$ and $F^w_i(0^{\Delta'(i)})$ is definite.
\end{claimproof}

\begin{claim}\label{claim:delta-extension-safe}
  Let $(w, \varrho, \Delta)$ be safe and $(w, \varrho, \Delta')$ valid with $\Delta' \supseteq \Delta$.
  Then $(w, \varrho, \Delta')$ is safe.
\end{claim}
\begin{claimproof}
  Let a valid $(w', \varrho, \Delta') \sqsupseteq (w, \varrho, \Delta')$ with $\dom(w') = \Sigma^{\leq s_i}$ for some $i\in \N$ and a $W\subseteq \Sigma^{d_i}$ with $W \cap \mathcal{S}_{d_i} \neq \emptyset$ be given.
  By Claim~\ref{claim:delta-restriction-valid}, $(w', \varrho, \Delta) \sqsupseteq (w, \varrho, \Delta)$ is valid and thus, by Definition~\ref{def:safe}, there exists a valid $(w'', \varrho, \Delta) \sqsupsetneq (w', \varrho, \Delta)$ s.t.\ $\dom(w'') = \Sigma^{\leq s_{i+1}}$ and $w'' \cap \Sigma^{d_i} = W$.
  By Observation~\ref{obs:v1-v4-no-delta} it now suffices to show that V\ref{V5} holds for $(w'', \varrho, \Delta')$ as well.
  This follows from Claim~\ref{claim:v5-holds-for-extension} since $w'' \sqsupseteq w$ and $(w, \varrho, \Delta')$ is valid.
\end{claimproof}

\begin{claim}\label{claim:restriction-on-rho-valid}
  Let $(w, \varrho, \Delta)$ be valid.
  Then $(w, \varrho', \Delta)$ is valid for every restriction $\varrho' \subseteq \varrho$.
\end{claim}
\begin{claimproof}
  By Observation~\ref{obs:v2-v5-no-rho}, V\ref{V2}--\ref{V5} hold for $(w, \varrho', \Delta)$ if and only if they hold for $(w, \varrho, \Delta)$.
  Thus we only need to show that V\ref{V1} also holds.
  Let $v \in \dom(w)$.
  \begin{enumerate}[{Case }1:]
  \item $v\in C$. Then V\ref{H1} holds for $(w, \varrho', \Delta)$ and $v$.
  \item $v\in C_j$ for some $j \notin \dom(\varrho)$.
    Because $\dom(\varrho) \supseteq \dom(\varrho')$, V\ref{H2} holds for $(w, \varrho', \Delta)$ and $v$.
  \item $v\in C_j$ for some $j \in \dom(\varrho)$, and $\abs*{v} < \varrho(j)$.
    If $j \in \dom(\varrho')$, it holds that $\varrho'(j) = \varrho(j) > \abs*{v}$ and thus V\ref{H3} holds for $(w, \varrho', \Delta)$ and $v$.
    Otherwise $j \notin \dom(\varrho')$ and V\ref{H2} holds for $(w, \varrho', \Delta)$ and $v$.
  \item $v \in C$ and $w(v) \in \beta^w(v)$. Thus V\ref{H4} holds for $(w, \varrho', \Delta)$.
  \end{enumerate}
\end{claimproof}

\begin{claim}\label{claim:extensions-of-rho-valid}
  Let $(w, \varrho, \Delta)$ be valid and $\varrho' \colon \N^+ \to D$ with $\varrho' \supseteq \varrho$.
  If V\ref{H4} holds for $(w, \varrho', \Delta)$ and $v$ for any $v \in \mathcal{R}_{\varrho'} \setminus \mathcal{R}_{\varrho}$, $(w, \varrho', \Delta)$ is valid.
\end{claim}
\begin{claimproof}
  By Observation~\ref{obs:v2-v5-no-rho} it suffices to prove that V\ref{V1} holds for $(w, \varrho', \Delta)$.
  Let $v\in \dom(w)$.
  \begin{enumerate}[{Case }1:]
  \item V\ref{H1} holds for $(w, \varrho, \Delta)$.
    Then $v \notin C$ and thus V\ref{H1} holds for $(w, \varrho', \Delta)$.
  \item V\ref{H2} holds for $(w, \varrho, \Delta)$ and hence $v \in C_j$ for some $j \in \N^+ \setminus \dom(\varrho)$.
    If $j \notin \dom(\varrho')$, V\ref{H2} holds for $(w, \varrho', \Delta)$ and $v$.
    Otherwise $j\in \dom(\varrho')$.
    If $\abs*{v} < \varrho'(j)$, V\ref{H3} holds for $(w, \varrho', \Delta)$ and $v$.
    Otherwise $v \in \mathcal{R}_{\varrho'} \setminus \mathcal{R}_{\varrho}$ and thus, by assumption, V\ref{H4} holds for $(w, \varrho', \Delta)$.
  \item V\ref{H3} holds for $(w, \varrho, \Delta)$.
    Then V\ref{H3} holds for $(w, \varrho', \Delta)$ and $v$.
  \item V\ref{H4} holds for $(w, \varrho, \Delta)$.
    Then V\ref{H4} holds for $(w, \varrho', \Delta)$ and $v$.
  \end{enumerate}
\end{claimproof}

\begin{claim}\label{claim:breaking-promises}
  Let $(w, \varrho, \Delta)$ be safe and let $j \in \N^+ \setminus \dom(\varrho)$ be given.
  Define $\varrho' \coloneqq \varrho \cup \set*{j \mapsto \abs*{\abs*{w}}}$.
  If $(w, \varrho', \Delta)$ is not safe, then there is a valid $(w', \varrho, \Delta) \sqsupseteq (w, \varrho, \Delta)$ s.t.\ $L(N^{w''}_j) \neq \Sigma^{*}$ for all $w'' \sqsupseteq w'$.
\end{claim}
\begin{claimproof}
  We will first prove that $(w, \varrho', \Delta)$ is valid.
  Note that $\abs*{\abs*{w}} \in D$ by Observation~\ref{obs:first-undefined-for-valid} and thus $\ran(\varrho') \subseteq D$.
  By Observation~\ref{obs:v2-v5-no-rho} it is therefore sufficient to show that V\ref{V1} holds for $(w, \varrho', \Delta)$.
  For this let $v \in \dom(w)$ be given.
  As V\ref{V1} holds for $(w, \varrho, \Delta)$ and $v$, we have the following cases:
  \begin{enumerate}[{Case }1:]
  \item $v \notin C$.
    Then V\ref{H1} holds for $(w, \varrho', \Delta)$ and $v$.
  \item $v \in C_{\hat{\jmath}}$ for some $\hat{\jmath} \in \N^+ \setminus \dom(\varrho)$.
    If $\hat{\jmath} \neq j$, it holds that $\hat{\jmath} \notin \dom(\varrho) \cup \set*{j} = \dom(\varrho')$ and thus V\ref{H2} holds for $(w, \varrho', \Delta)$ and $v$.
    If $\hat{\jmath} = j$, we have $\abs*{v} < \abs*{\abs*{w}} = \varrho'(j)$ and thus V\ref{H3} holds for $(w, \varrho', \Delta)$ and $v$.
  \item $v \in C_{\hat{\jmath}}$ for some $\hat{\jmath} \in \dom(\varrho)$ with $\abs*{v} < \varrho(\hat{\jmath})$.
    Hence V\ref{H3} holds for $(w, \varrho', \Delta)$ and $v$.
  \item $v \in C$ and $w(v) \in \beta^w(v)$.
    Then V\ref{H4} holds for $(w, \varrho', \Delta)$ and $v$.
  \end{enumerate}
  Now assume that for all valid $(w', \varrho, \Delta) \sqsupseteq (w, \varrho, \Delta)$ and all $v \in C \cap \dom(w')$ it holds that
  \begin{equation}\label{eq:assumption-no-broken-promise}
    \alpha^{w'}(j, u) \neq \emptyset.
  \end{equation}
  We will prove that this implies that $(w, \varrho', \Delta)$ is safe.
  Let $(\tilde{w}, \varrho', \Delta) \sqsupseteq (w, \varrho', \Delta)$ be valid with $\dom(\tilde{w}) = \Sigma^{\leq s_i}$ for some $i \in \N$ and let $W \subseteq \Sigma^{d_i}$ be nonempty with $W \cap \mathcal{S}_{d_i} \neq \emptyset$.
  Since $(w, \varrho, \Delta)$ is safe and by Claim~\ref{claim:restriction-on-rho-valid} $(\tilde{w}, \varrho, \Delta)$ is valid, there is a valid $(w', \varrho, \Delta) \sqsupsetneq (\tilde{w}, \varrho, \Delta)$ with $\dom(w') = \Sigma^{\leq s_{i+1}}$ and $w' \cap \Sigma^{d_i} = W$.
  Consider the partial oracle $\hat{w}$ with $\dom(\hat{w}) = \dom(w')$ defined by
  \begin{equation*}
    \hat{w}(v) \coloneqq
    \begin{cases}
      \min{\beta^{w'}(v)} & \text{if } \abs*{v} = s_{i+1} \land v \in C_j\\
      w'(v) & \text{otherwise.}
    \end{cases}
  \end{equation*}
  This $\hat{w}$ is well-defined as, by the assumption~(\ref{eq:assumption-no-broken-promise}), we have $\alpha^{w'}(v) \neq \emptyset$ and thus $\beta^{w'}(v) \neq \emptyset$ in the first case.
  
  By definition, $\hat{w}$ and $w'$ agree on $\Sigma^{< s_{i+1}}$.
  From $\dom(\tilde{w}) = \Sigma^{\leq s_i} \subseteq \Sigma^{< s_{i+1}}$ we obtain $\hat{w}(v) = w'(v) = \tilde{w}(v)$ for $v \in \dom(\tilde{w})$ and therefore $\hat{w} \sqsupsetneq \tilde{w}$.
  Moreover, this yields that $\hat{w} \cap \Sigma^{d_i} = w' \cap \Sigma^{d_i} = W$.
  We now need to verify that $(\hat{w}, \varrho', \Delta)$ is valid.
  We achieve this in two steps: We begin by proving that $(\hat{w}, \varrho, \Delta)$ is valid and only then prove that the extension on $\varrho$ remains valid.

  Let $v \in \dom(\hat{w})$ and $\hat{w}(v) \neq w'(v)$ be given.
  By definition, it holds that $\abs*{v} = s_{i+1}$. We further obtain
  \begin{equation}\label{eq:h4-holds-by-def}
    \hat{w}(v) \in \beta^{w'}(v) \overset{\text{Obs.~\ref{obs:accepting-paths-depend-on-shorter}}}= \beta^{\hat{w}}(v)
  \end{equation}
  proving that V\ref{H4} holds for $(\hat{w}, \varrho, \Delta)$ and $v$ as well as $(\hat{w}, \varrho', \Delta)$ and $v$.
  Since $(w', \varrho, \Delta)$ is valid, $(\hat{w}, \varrho, \Delta)$ is valid by Claim~\ref{claim:honest-modification-remains-valid}.

  Let $v \in \mathcal{R}_{\varrho'} \setminus \mathcal{R}_{\varrho}$ and hence $v \in C_j$.
  If $v \in \dom(\tilde{w})$, one of V\ref{H1}--V\ref{H4} must hold for $(\tilde{w}, \varrho', \Delta)$ and $v$.
  Since $R_{\varrho'}$ is exactly the set of words for which V\ref{H1}--V\ref{H3} cannot hold, V\ref{H4} must hold for $(\tilde{w}, \varrho', \Delta)$ and $v$.
  If on the other hand $v \in \dom(\hat{w}) \setminus \dom(\tilde{w})$, it holds that $v \in C$ and hence $\abs*{v} \in S$.
  Recall that $v \notin \dom(\tilde{w})$ and $v \in \dom(\hat{w})$. 
  We obtain $\abs*{v} > s_i$ and $\abs*{v} \leq s_{i+1}$, and thus $\abs*{v} = s_{i+1}$.
  Then, by equation~(\ref{eq:h4-holds-by-def}), V\ref{H4} holds for $(w, \varrho', \Delta)$ and $v$.
  Because V\ref{H4} holds for $(w, \varrho', \Delta)$ and all $v \in \mathcal{R}_{\varrho'} \setminus \mathcal{R}_{\varrho}$, $(w, \varrho', \Delta)$ is valid by claim~\ref{claim:extensions-of-rho-valid}.
  This concludes the proof that $(w, \varrho', \Delta)$ is safe.

  It follows that if $(w, \varrho', \Delta)$ is not safe, the assumption~(\ref{eq:assumption-no-broken-promise}) must be false and hence there exists a valid $(w', \varrho, \Delta) \sqsupseteq (w, \varrho, \Delta)$ s.t.\ there is a $u \in \Sigma^{*}$ with $\code(j, u) \in \dom(w')$ and $\alpha^{w'}(j, u) = \emptyset$.
  Because by Claim~\ref{claim:codewords-depend-on-shorter} $N^{w'}_j(u)$ is definite, we get $\alpha^{w''}(j, u) = \emptyset$ for any $w'' \sqsupseteq w'$ and therefore $u \notin L(N^{w''}_j) \neq \Sigma^{*}$.
\end{claimproof}

\subparagraph*{Path selectors.}
\begin{definition}\label{def:path-selectors}
  Let $(w, \varrho, \Delta)$ be valid.
 We call
  \begin{equation*}
    \mathcal{P}^w_{\varrho} \coloneqq\set*{p\colon \mathcal{R}_{\varrho}\cap \dom(w) \to \Sigma^{*} \mid \forall v \in \dom(p) \colon p(v) \in \alpha^w(v) \land w(v) = p(v)(0)}
  \end{equation*}
  the set of path selectors for $(w, \varrho, \Delta)$.
  An element of $\mathcal{P}^w_{\varrho}$ is called path selector for $(w, \varrho, \Delta)$.
  \\
  {(Meaning: A path selector provides us with witnesses for the correct encoding of codewords.)}
\end{definition}

\begin{claim}\label{claim:path-selectors-exist}
  For a valid $(w, \varrho, \Delta)$, the set $\mathcal{P}^w_{\varrho}$ is not empty.
\end{claim}
\begin{claimproof}
  For $c \in \mathcal{R}_{\varrho}$ we define the path selector $p$ as
  \begin{equation*}
    p(c) \coloneqq \lexmin \set*{a \in \alpha^w(c) \mid a(0) = w(c)}.
  \end{equation*}
  This is well-defined, since by Claim~\ref{claim:valid-implies-existing-path} the set is non-empty.
  Since $p \in \mathcal{P}^w_{\varrho}$, we have $\mathcal{P}^w_{\varrho} \neq \emptyset$.
\end{claimproof}

\begin{observation}\label{obs:restricting-path-selectors}
  Let $(w, \varrho, \Delta)$ and $(w', \varrho, \Delta) \sqsupseteq (w, \varrho, \Delta)$ be valid.
  For any $p' \in \mathcal{P}^{w'}_{\varrho}$, the restriction $p \subseteq p'$ with $\dom(p) = \mathcal{R}_{\varrho} \cap \dom(w)$ is a path selector for $(w, \varrho, \Delta)$.
\end{observation}

\subparagraph*{Dependencies.}
We develop a notion of how the encoded answers for codewords depend on each other.
 This will allow us to change parts of the oracle while fixating the answer for some codewords.
\begin{definition}\label{def:dependency-graph}
  Let a valid triple $(w, \varrho, \Delta)$ as well as a $p \in \mathcal{P}^w_{\varrho}$ be given.
  Then we define the graph $G^w_p = (V, E)$ with
  \begin{equation*}
    V = \dom(w)
  \end{equation*}
  and
  \begin{equation*}
    E = \set*{(u,v) \mid u \in \mathcal{R}_{\varrho} \land v \in Q^w_{p(u)}(u)}.
  \end{equation*}
\end{definition}

\begin{definition}
  Define the neighbourhood of a vertex $u\in \Sigma^{*}$ as
  \begin{equation*}
    \neighb^w_p(u) = \set*{v \mid (u,v) \in E}.
  \end{equation*}
  The set $R^w_p(u)$ of vertices reachable from $u$ is the transitive hull of $\set*{u}$ under $\neighb^w_p$, i.e. the smallest set $S$ with $u \in S$ and
  \begin{equation*}
    v \in S \Rightarrow \neighb^w_p(v) \subseteq S.
  \end{equation*}
\end{definition}

\begin{claim}\label{claim:only-codewords-have-dependencies}
  If $(w, \varrho, \Delta)$ is valid, then $R^w_p(u) = \set*{u}$ for all $u \in \dom(w) \setminus \mathcal{R}_{\varrho}$ and $p\in \mathcal{P}^w_{\varrho}$.
\end{claim}
\begin{claimproof}
  \begin{equation*}
    u \notin \mathcal{R}_{\varrho} \Rightarrow \forall v\in \dom(w)\colon (u,v) \notin E \Rightarrow \neighb^w_p(u) = \emptyset \Rightarrow R^w_p = \set*{u}.
  \end{equation*}
\end{claimproof}

\begin{claim}\label{claim:certificate-vs-query-length}
  \begin{equation*}
    \sum_{v\in \neighb^w_p(u)} (\abs*{v} + 1) \leq \frac{\abs*{u}}{2}.
  \end{equation*}
\end{claim}
\begin{claimproof}
  If $u\notin C$ the inequality holds since $\neighb^w_p(u) = \emptyset$.
  For $u = \code(i,x) \in C$ with $i \in \N^+$ and $x \in \Sigma^{*}$, Definition~\ref{def:codewords} ensures that $2p_i(\abs*{x}) \leq \abs*{u}$ and thus the computation $N^w_i(x)$ has a time bound of
  \begin{equation*}
    \label{eq:sum-of-query-lengths}
    p_i(x) \leq \frac{\abs*{u}}{2}.
  \end{equation*}
  Since every query $v$ to the oracle takes $\abs*{v}$ steps to write on the oracle tape and $1$ additional step to get the answer, the inequality follows.
\end{claimproof}

\begin{claim}\label{claim:reachable-are-smaller}
  Let $u \in \Sigma^{*}$ and $v \in R^w_p(u)$ with $v\neq u$ be given.
 It holds that $\abs*{v} < \abs*{u}$.
\end{claim}
\begin{claimproof}
  Let $(a, b)\in E$ be given.
  Then we have $a = \code(i,x)$ for some $i\in \N^+$ and $x \in \Sigma^{*}$, and $b \in Q^w_p(a)$, which is the set of words queried by $N_i^w(x)$ on the selected path $p(a)$.
  Since $N_i^w(x)$ has time bound $p_i(\abs*{x}) \overset{\text{Obs.~\ref{obs:codewords-longer-than-time-bound}}}< \abs*{a}$, it follows that $\abs*{b} < \abs*{a}$.

  Because of $v \in R^w_p(u)$, there must exist a path $u, \nu_1, \dots, \nu_m, v$ in $G^w_p$ with $(u, \nu_1) \in E$, $(\nu_m, v) \in E$ and $(\nu_i, \nu_{i+1}) \in E$ for $i \in \set*{1, \dots, m-1}$.
  We then get $\abs*{v} < \abs*{u}$ from transitivity of $<$.
\end{claimproof}
From Claim~\ref{claim:reachable-are-smaller} we also obtain
\begin{equation}\label{eq:root-of-assurances}
  \max R^w_p(u) = u.
\end{equation}

\begin{claim}\label{claim:assurances-small}
  \begin{equation*}
    \card{R^w_p(u)} \leq \frac{\abs*{u}}{2} + 1.
  \end{equation*}
\end{claim}
\begin{claimproof}
  We perform an induction over $\abs*{u}$.
  For $\abs*{u} = 0$ we obtain $R^w_p(u) =  \set*{\varepsilon}$.
  Now let $u\in \Sigma^{n}$ for some $n\in \N$ and assume that the claim holds for every $v \in \Sigma^{< n}$.
  We then obtain
  \begin{equation*}
    \card{R^w_p(u)} \leq 1 + \sum_{v\in \neighb^w_p(u)} \card{R^w_p(v)}.
  \end{equation*}
  By Claim~\ref{claim:reachable-are-smaller} it holds that $\abs*{v} < \abs*{u} = n$ and thus with the induction hypothesis $\card{R^w_p(v)} \leq \frac{\abs*{v}}{2} + 1$ for all $v \in \neighb^w_p(u)$. Hence
  \begin{align*}
    \card{R^w_p(u)} &\leq 1 + \sum_{v\in \neighb^w_p(u)} \left(\frac{\abs*{v}}{2} + 1\right) \\
                                 &\leq 1 + \sum_{v\in \neighb^w_p(u)} (\abs*{v} + 1) \\
    \overset{\text{Claim \ref{claim:certificate-vs-query-length}}}&\leq 1 + \frac{\abs*{u}}{2}.
  \end{align*}
\end{claimproof}

\begin{definition}\label{def:assurances}
  For a valid triple $(w, \varrho, \Delta)$ we call
  \begin{equation*}
    \mathcal{D}^w_{\varrho}(u) = \set*{\tau \colon R^w_p(u) \to \set*{0,1} \mid p \in \mathcal{P}^w_{\varrho} \land \forall v\in R^w_p(u) \colon \tau(v) = w(v)}
  \end{equation*}
  the set of assurances of $u$ if $u \in  \dom(w)$.
  An element of this set is just called an assurance of $u$.
  For $u \notin \dom(w)$ we define
  \begin{equation*}
    \mathcal{D}^w_{\varrho}(u) = \bigcup_{\substack{\text{valid }(w', \varrho, \Delta) \sqsupseteq (w, \varrho, \Delta)\\ \land u \in \dom(w')}}  \mathcal{D}^{w'}_{\varrho}(u).
  \end{equation*}
\end{definition}

\begin{observation}\label{obs:assurances-finite}
  $\mathcal{D}^w_{\varrho}(u)$ is a finite set.
\end{observation}

\begin{claim}\label{claim:assurance-always-exists}
  If $(w, \varrho, \Delta)$ is valid and $u \in \dom(w)$, then $\mathcal{D}^w_{\varrho}(u) \neq \emptyset$. 
\end{claim}
\begin{claimproof}
  By Claim~\ref{claim:path-selectors-exist} $\mathcal{P}_{\varrho} \neq \emptyset$ and hence there is a $p\in \mathcal{P}^w_{\varrho}$.
  Then the graph $G^w_p$ and, because $u \in \dom(w)$, $R^w_p(u)$ are defined.
  Define $\tau\colon R^w_p(u) \to \Sigma$ with $v \mapsto w(v)$.
  Then $\tau\in \mathcal{D}^w_{\varrho}(u)$ and thus $\mathcal{D}^w_{\varrho}(u) \neq \emptyset$.
\end{claimproof}

\begin{claim}\label{claim:assurances-agree}
  Let $(w, \varrho, \Delta)$ be valid and let $\tau \in \mathcal{D}^w_{\varrho}(u)$ for a $u \in \Sigma^{*}$.
  Then $\tau$ and $w$ agree.
  If $u \in \dom(w)$, it even holds that $\tau \subseteq w$.
\end{claim}
\begin{claimproof}
  By Definition~\ref{def:assurances} exists a $w' \sqsupseteq w$ s.t.\ $u \in \dom(w')$ and $\tau \in \mathcal{D}^{w'}_{\varrho}(u)$.
  Thus $\tau(u) = w'(u)$ for all $u \in \dom(\tau)$.
  Since $w'$ extends $w$, we get $w(u) = w'(u)$ for $u \in \dom(w') \cap \dom(w) = \dom(w)$.
  Hence for $u \in \dom(w) \cap \dom(\tau)$ it holds that $\tau(u) = w'(u) = w(u)$ and thus $\tau$ and $w$ agree.
  For $u \in \dom(w)$, it additionally holds that $\dom(\tau) \subseteq \dom(w)$ and thus $\tau \subseteq w$.
\end{claimproof}

\begin{observation}\label{obs:assurances-of-extension-when-defined}
  Let $(w, \varrho, \Delta)$ and $(w', \varrho, \Delta) \sqsupseteq (w, \varrho, \Delta)$ be valid.
  For $u \in \dom(w)$, it holds that $\mathcal{D}^{w'}_{\varrho}(u) = \mathcal{D}^w_{\varrho}(u)$.
  This follows from Observation~\ref{obs:restricting-path-selectors}.
\end{observation}

\begin{claim}\label{claim:assurances-of-extension-when-undefined}
  Let $(w, \varrho, \Delta)$ and $(w', \varrho, \Delta) \sqsupseteq (w, \varrho, \Delta)$ be valid.
  Then $\mathcal{D}^{w'}_{\varrho}(u) \subseteq \mathcal{D}^w_{\varrho}(u)$ for any $u \in \Sigma^{*}$.
\end{claim}
\begin{claimproof}
  \begin{enumerate}[{Case }1]
  \item $u \in \dom(w)$.
 Then we obtain equality from Observation~\ref{obs:assurances-of-extension-when-defined}.
  \item $u \in \dom(w') \setminus \dom(w)$.
 Because $(w', \varrho, \Delta) \sqsupseteq (w, \varrho, \Delta)$ is valid, we obtain
    \begin{equation*}
      \mathcal{D}^{w'}_{\varrho}(u) \subseteq \bigcup_{\substack{\text{valid }(w'', \varrho, \Delta) \sqsupseteq (w, \varrho, \Delta)\\ \land u \in \dom(w'')}}  \mathcal{D}^{w''}_{\varrho}(u) = \mathcal{D}^w_{\varrho}(u).
    \end{equation*}
  \item $u \notin \dom(w')$.
 Since $(w'', \varrho, \Delta) \sqsupseteq (w', \varrho, \Delta) \implies (w'', \varrho, \Delta) \sqsupseteq (w, \varrho, \Delta)$, it holds that
    \begin{equation*}
      \mathcal{D}^{w'}_{\varrho}(u) = \bigcup_{\substack{\text{valid }(w'', \varrho, \Delta) \sqsupseteq (w', \varrho, \Delta)\\ \land u \in \dom(w'')}}   \mathcal{D}^{w''}_{\varrho}(u) \subseteq \bigcup_{\substack{\text{valid }(w'', \varrho, \Delta) \sqsupseteq (w, \varrho, \Delta)\\ \land u \in \dom(w'')}}  \mathcal{D}^{w''}_{\varrho}(u) = \mathcal{D}^w_{\varrho}(u).
    \end{equation*}
  \end{enumerate}
\end{claimproof}

\begin{claim}\label{claim:deps-irrelevant-lengths-to-zero}
  Let $(w, \varrho, \Delta)$ be valid, $Q \subseteq \Sigma^{*}$, and $\tau_q \in \mathcal{D}^w_{\varrho}(q)$ for $q \in Q$ s.t.\ the $\tau_q$ pairwise agree.
  Define $\mathcal{T} \coloneqq \bigcup_{q\in Q} \tau_q$.
  For every $v \in \dom(\mathcal{T})$ with $\abs*{v} \notin S \cup D$ it holds that $\mathcal{T}(v) = 0$.
\end{claim}
\begin{claimproof}
  Let $v \in \dom(\mathcal{T})$ and $\abs*{v} \notin S \cup D$ be given.
  Then $v \in \dom(\tau_q)$ for some $q \in Q$.
  Since $\tau_q \in \mathcal{D}^w_{\varrho}(q)$, there exists a valid $(w', \varrho, \Delta)\sqsupseteq (w, \varrho, \Delta)$ with $\tau_q \subseteq w'$.
  As V\ref{V2} holds for $(w', \varrho, \Delta)$, it follows that $\tau_q(v) = w'(v) \s{\text{V\ref{V2}}}= 0$.
\end{claimproof}

\subparagraph{Conflict Graphs}

\begin{definition}\label{def:conflict-graph}
  Let $(w, \varrho, \Delta)$ be safe, $Q \subseteq \Sigma^{*}$, and $T_q \subseteq D_{\varrho}^w(q)$ for $q \in Q$.
 Then the conflict graph $\Gamma(\bigcup_{q\in Q} T_q) \coloneqq(V, E)$ is given by
  \begin{equation*}
    V = \bigcup_{q \in Q}T_q
  \end{equation*}
  and
  \begin{equation*}
    E = \set*{\set*{\tau_a, \tau_b} \in \binom{V}{2}\mid \exists w \in \dom(\tau_a) \cap \dom(\tau_b) \colon \tau_a(w) \neq \tau_b(w)}.
  \end{equation*}
\end{definition}

\begin{lemma}[\cite{gs22}]\label{glock22}
  Let $G = (V,E) = \Gamma(\bigcup_{q \in Q}T_q)$ be a conflict graph.
  The average degree $\overline{d}_G(U)$ of a $U \subseteq V$ is defined as
  \begin{equation*}
    \overline{d}_G(U) \coloneqq \frac{1}{\card{U}} \sum_{u\in U} d_G(u),
  \end{equation*}
  where $d_G(u) \coloneqq \card{\set*{v \in V \mid \set*{u, v} \in E}}$.
  If there is an $M \in \N$ with $\overline{d}_G(T_q) \leq M$ and $\card{T_q} \geq 6 M$ for all $q\in Q$, there exists a selection $\tau_q\in T_q$ for all $q\in Q$ s.t. $\set*{\tau_q \mid q \in Q}$ is an independent set in $G$.
\end{lemma}

\section{Oracle construction}\label{sec:oracle}

We construct the following oracle $O$:
\begin{theorem}\label{thm:main-oracle}
  There exists an oracle $O$ and a total search problem $\mathcal{S} \in \TFNP^O$ such that the following holds:
  \begin{itemize}
  \item \hQp{} holds relative to $O$.
  \item \hQ{} fails relative to $O$.
  \item $S \in \TFNP'^O \setminus \FP^O$.
  \end{itemize}
\end{theorem}

\paragraph*{Construction}
Towards a total search problem $\mathcal{S}^O$ we define
\begin{equation*}
  \mathcal{S}^O \coloneqq \set*{(u, v) \mid \abs*{u} = \abs*{v} \in D \land v \in O} \cup \set{(u, 0^{\abs*{n}}) \mid \abs*{u} \notin D}.
\end{equation*}
and
\begin{equation*}
  \mathcal{S}'^O \coloneqq \set*{(u,v) \in \Sigma^{*} \times \Sigma^{*} \mid (u, v 0^{\abs*{u} - l(\abs*{u}) }) \in \mathcal{S}^O}
\end{equation*}
We then need to ensure during the construction that for every $d\in D$ there is a $v \in O \cap \mathcal{S}_d$.
Since our definition of valid enforces this via V\ref{V4}, it is sufficient to construct a series of valid triples with growing partial oracles.

For a given safe $(w_i, \varrho_i, \Delta_i)$ for $i \in \N^+$, we first construct a safe $(w'_i, \varrho_i, \Delta_{i+1}) \sqsupsetneq (w_i, \varrho_i, \Delta_i)$ with $\dom(\Delta_{i+1}) = \dom(\Delta_i) \cup \set*{i}$.
The existence of such an extension is guaranteed by Lemma~\ref{lem:diagonalization-always-possible}.
If $(w'_i, \varrho', \Delta_{i+1})$ with $\varrho' \coloneqq \varrho \cup \set*{i \mapsto \abs*{\abs*{w'_i}}}$ is safe, we define $w_{i+1} \coloneqq w'_i$ and $\varrho_{i+1} \coloneqq \varrho'$ to get the next safe triple $(w_{i+1}, \varrho_{i+1}, \Delta_{i+1})$.
Note that $\ran(\varrho') \subseteq D$ by Observation~\ref{obs:first-undefined-for-valid}.
Otherwise Claim~\ref{claim:breaking-promises} yields a $w_{i+1} \sqsupseteq w'$ s.t.\ $(w_{i+1}, \varrho_i, \Delta_{i+1})$ is valid and $L(N^w_i) \neq \Sigma^{*}$ for all $w \sqsupseteq w_{i+1}$.
In that case we define $\varrho_{i+1} \coloneqq \varrho_i$, and again $(w_{i+1}, \varrho_{i+1}, \Delta_{i+1})$ is safe.

By Claim~\ref{claim:base-triple-safe} $(w_1, \varrho_1, \Delta_1) = (0^7, \emptyset, \emptyset)$ is safe.
Thus we get a well defined sequence of valid triples $(w_1, \varrho_1, \Delta_1)\sqsubsetneq (w_2, \varrho_2, \Delta_2) \sqsubsetneq \dots$ where $w_i \sqsubsetneq w_{i+1}$ by always choosing the quasi-lexicographically minimal extension, and we define
\begin{equation*}
  \begin{matrix}
    O := \lim\limits_{i \to \infty} w_i, & \varrho \coloneqq \lim\limits_{i \to \infty} \varrho_i, & \Delta = \lim\limits_{i \to \infty} \Delta_i.
  \end{matrix}
\end{equation*}

\begin{claim}\label{claim:Sc-is-total}
  $\mathcal{S}^O$ and $\mathcal{S}'^O$ are total search problems.
\end{claim}
\begin{claimproof}
  Let $u \in \Sigma^{*}$ be given.
  If $\abs*{u} \notin D$, then by definition we have $(u,0^{\abs*{u}}) \in \mathcal{S}^O$ and thus $(u, 0^{l(\abs*{u})}) \in \mathcal{S}'^O$.
  Otherwise $\abs*{u} \in D$ and thus $\abs*{u} = d_k$ for some $k\in \N$.
  Since $(w_{k+1}, \varrho_{k+1}, \Delta_{k+1})$ is valid and $\dom(w_{k+1}) = \Sigma^{\leq s_i}$ with $s_i > d_{k+1}$ for some $i\in \N$, V\ref{V4} guarantees the existence of a $v\in \mathcal{S}_{d_k}$ with $w_{k+1}(v) = 1$ and hence $v \in O$.
  Because $\abs*{v} = d_k$, we obtain $(u,v) \in \mathcal{S}^O$. By Definition~\ref{def:searchspace} it holds that $v = v' 0^{d_k - l(d_k)}$ for some $v \in \Sigma^{l(d_k)}$ and thus
  $(u, v') \in \mathcal{S}'^O$.
\end{claimproof}

\begin{claim}\label{claim:Sc-in-TFNP}
  $\mathcal{S}\in {\TFNP}^O$.
\end{claim}
\begin{claimproof}
  Claim~\ref{claim:Sc-is-total} shows that a solution always exists.
  By definition of $\mathcal{S}^O$, it must hold that $\abs*{y} = \abs*{x}$ for any $(x,y) \in \mathcal{S}^O$.
  Given $(x,y) \in \Sigma^{*}$, we can perform the following operations in polynomial time.
  \begin{enumerate}
  \item Check whether $\abs*{x} \in D$ (with an algorithm similar to Listing~\ref{lst:computing-next-s}).
  \item If $x \in D$, verify $\abs*{y} = \abs*{x}$ and $y \in O$.
  \item If $x \notin D$, verify $y = 0^{\abs*{x}}$.
  \end{enumerate}
  Thus $\mathcal{S}^O \in \TFNP^{O}$.
\end{claimproof}

\begin{claim}\label{claim:Sc-in-TFNPp}
  $\mathcal{S'}\in {\TFNP'}^O$.
\end{claim}
\begin{claimproof}
  Claim~\ref{claim:Sc-is-total} shows that a solution always exists.
  By definition of $\mathcal{S}'^O$, it must hold that $\abs*{y} = l(\abs*{x}) \leq \lceil \log{\abs*{u}} \rceil^2$ for any $(x,y) \in \mathcal{S}'^O$.
  Given $(x,y) \in \Sigma^{*}$, we can perform the following operations in polynomial time.
  \begin{enumerate}
  \item Check whether $\abs*{x} \in D$ (with an algorithm similar to Listing~\ref{lst:computing-next-s}).
  \item If $x \in D$, verify $\abs*{y} = l(x)$ and $y 0^{\abs*{x} - l(\abs*{x})} \in O$.
  \item If $x \notin D$, verify $y = 0^{l(\abs*{x})}$.
  \end{enumerate}
  Thus $\mathcal{S}'^O \in \TFNP'^{O}$.
\end{claimproof}

\begin{claim}\label{claim:Sc-not-FP}
  $\mathcal{S}^O, \mathcal{S}'^O \notin_c \FP^O$.
\end{claim}
\begin{claimproof}
  Assume that $\mathcal{S}^O \in_c \FP^O$ via a transducer $F_i$.
  Consider $(w_{i+1}, \varrho_{i+1}, \Delta_{i+1})$.
  Since for $j\in \N^+$ it holds that $\dom(\Delta_{j+1}) = \set*{1, \dots, j}$, we have $i \in \dom(\Delta_{i+1})$.
  By V\ref{V5-diagonalized},
  \begin{equation*}
    w_{i+1}(F^{w_{i+1}}_i(0^{\Delta_{i+1}(i)})) = 0 \overset{\text{V\ref{V5-definite}}} \Rightarrow  w_{i+1}(F^O_i(0^{\Delta_{i+1}(i)})) = 0 \overset{w_{i+1} \sqsubseteq O}\Rightarrow  F^O_i(0^{\Delta_{i+1}(i)}) \notin O.
  \end{equation*}
  By definition $\Delta_{i+1}(i) \in D$.
  Hence $\mathcal{S}^{O}(0^{\Delta_{i+1}(i)}) \in O$, but $F_i^O(0^{\Delta_{i+1}(i)}) \notin O$.
  This contradicts the assumption that $\mathcal{S}$ is solved by transducer $F_i$.
  The proof for $\mathcal{S}'^O \notin_c \FP^O$ is analogous.
\end{claimproof}

\begin{claim}
  For every $i\in \N^+$ with $L(N_i^O) = \Sigma^{*}$ it holds that $i \in \dom(\varrho)$.
\end{claim}
\begin{claimproof}
  Let $i \in \N^+$ such that $i \notin \dom(\varrho)$.
  Then, for the construction of the $(i+1)$st triple, we explicitly chose $w_{i+1}$ such that $N^{w_{i+1}}_i(v)$ is definite for some $v \in \dom(w_{i+1})$ and has no accepting paths.
  Thus $L(N^O_i) \neq \Sigma^{*}$.
\end{claimproof}

We will now prove the key lemma for our construction with which we ensure that we can always diagonalize.
This proof spans several pages and is broken down into a sequence of smaller claims.
\begin{lemma}\label{lem:diagonalization-always-possible}
  Let $(w, \varrho, \Delta)$ be safe and let $j \notin \dom (\Delta)$.
  There is a $w' \sqsupseteq w$ and $d\in D$ such that $(w', \varrho, \Delta')$ is safe for $\Delta' = \Delta \cup \set*{j \mapsto d}$.
\end{lemma}
\begin{proof}
  Let $\hat{k} \coloneqq \lceil \log{j} \rceil + 1$.
 By Claim~\ref{claim:constant-depth-standard-extensions}, it holds that
  \begin{equation}\label{eq:constant-access-above}
    p_j(d_i) < s_{i + \hat{k} + 1}
  \end{equation}
  for all $i \in \N$.
  \begin{definition}
    For $i \in \set{0, \dots, \hat{k}}$ we define polynomials
    \begin{equation*}
      r_i(n) \coloneqq (26 \cdot (p_j(n))^2)^{\hat{k}-i} \cdot p_j(n).
    \end{equation*}
  \end{definition}
  \begin{observation}\label{obs:r-grows-downward}
    By this definition it holds that
    \begin{equation}
      \label{eq:ri-falls-quadratic-in-i}
      r_i(n) = 26 \cdot (p_j(n))^2 \cdot r_{i+1}(n).
    \end{equation}
  \end{observation}
  Since $(w, \varrho, \Delta)$ is valid, we have $d \coloneqq \abs*{\abs*{w}} = d_m$ for some $m\in \N$.
 W.l.o.g.\ we may assume that
  \begin{equation}
    \label{eq:r0-less-searchspace}
    r_0(d) < 2^{\lceil \log{d}\rceil^2} = \mathcal{S}_d,
  \end{equation}
  because we can use the safe property of $(w, \varrho, \Delta)$ to validly extend $w$ until we reach a sufficiently large $d$.
  Such a $d$ exists because of Observation~\ref{obs:searchspace-quasipoly-asymptotically} and $r_0 \in \oh(2^{\log^2{n}})$.
  Additionally we define $\Delta' \coloneqq \Delta \cup \set*{j \mapsto d}$
  and $k\in \N$ as the unique integer with
  \begin{equation}
    \label{eq:transducer-time-bound-on-A}
    s_{m+k} \leq p_j(d_m) < s_{m+k+1}.
  \end{equation}
  Note that $\ran(\Delta') \subseteq D$ holds.
  We obtain  $p_j(d_m) < s_{m+\hat{k}+1}$ from equation~(\ref{eq:constant-access-above}) and thus $k \leq \hat{k}$.

  We now inductively define an extension $A \sqsupseteq w$ that may not itself be valid, but that has the following property:
  For any sufficiently small set $W \subseteq \dom(A)$, there is a valid $(w', \varrho, \Delta) \sqsupseteq (w, \varrho, \Delta)$ on s.t.\ $A$ and $w'$ agree on $W$.
  We provide a rigorous definition of ``sufficiently small'' in Claim~\ref{claim:A-can-be-realised}.
  \begin{definition}\label{def:standard-extension}
    Let $A_0 \sqsupseteq w$ with $\dom(A_0) = \Sigma^{< s_{(m+1)}}$ be defined as
    \begin{equation*}
      A_0(u) \coloneqq
      \begin{cases}
        w(u) & \text{if } u \in \dom(w) \\
        0 & \text{otherwise}
      \end{cases}
    \end{equation*}
    and let $A_{i+1} \sqsupseteq A_i$ with $\dom(A_{i+1}) = \Sigma^{< s_{(m+i+2)}}$ be defined for $u \notin \dom(A_i)$ via
    \begin{enumerate}[{A}1.]
    \item\label{A-codeword} If $u\in \mathcal{R}_{\varrho}$:
      \begin{enumerate}[a.]
      \item\label{A-free} If there is a $\tau \in \mathcal{D}^w_{\varrho}(u)$ that agrees with $A_i$, then $A_{i+1}(u) \coloneqq \tau(u)$.
        If there are $\tau_0, \tau_1 \in \mathcal{D}^w_{\varrho}(u)$, s.t.\ that both agree with $A_i$,  $\tau_0(u) = 0$, and $\tau_1(u) = 1$, we define $A_{i+1}(u) \coloneqq 0$.
      \item\label{A-no-forced-1} If there is no $W \subseteq \dom(A_i)$ with $\card{W} \leq \frac{{r_{i+1}(d)}}{2}$ such that for all valid $(w', \varrho, \Delta) \sqsupseteq (w, \varrho, \Delta)$ that agree with $A_i$ on $W$ it holds that $w'(u) = 1$, then we define $A_{i+1}(u) \coloneqq 0$
      \item\label{A-no-forced-0} Otherwise we define $A_{i+1}(u) \coloneqq 1$.
      \end{enumerate}
    \item\label{A-no-codeword} If $u \notin \mathcal{R}_{\varrho}$, we define $A_{i+1}(u) \coloneqq 0$.
    \end{enumerate}
    Define $A \coloneqq A_k$.
  \end{definition}

  \begin{claim}\label{claim:assurances-bound-by-query-machine-time}
    For every $u\in \dom(A)$ and every $\tau \in \mathcal{D}^w_{\varrho}(u)$ it holds that $\card{\dom(\tau)} \leq p_j(d)$.
  \end{claim}
  \begin{claimproof}
    First assume that $u \in C$.
    From Definition~\ref{def:codewords} we can see that $2 \leq \abs*{u} \in S$, therefore we get $\abs*{u} \leq 2\abs*{u} - 2$, and hence
    \begin{equation}\label{eq:query-length-at-least-2}
      \frac{\abs*{u}}{2} \leq \abs*{u} - 1.
    \end{equation}
    Since $\tau \in \mathcal{D}^w_{\varrho}(u)$, it must hold that $\dom(\tau) = R^{w'}_p(u)$ for a $w'\sqsupseteq w$ and $p \in \mathcal{P}^{w'}_{\varrho}$.
    We can then invoke Claim~\ref{claim:assurances-small} to get
    \begin{equation*}
      \card{\dom(\tau)} = \card{R^{w'}_p(u)} \leq \frac{\abs*{u}}{2} + 1 \s{\text{(\ref{eq:query-length-at-least-2})}}\leq \abs*{u}.
    \end{equation*}
    Since $\dom(A) = \Sigma^{<s_{m+k+1}}$, we get $\abs*{u} \leq s_{m + k} \leq p_j(d)$ for any $u \in C \cap \dom(A)$ by definition of $k$, and thus it follows that $\card{\dom(\tau)} \leq p_j(d)$.

    Now assume that $u \notin C$.
    It holds that $u \notin \mathcal{R}_{\varrho}$, and thus by Claim~\ref{claim:only-codewords-have-dependencies} $R^{w'}_p(u) = \set*{u}$ for any $w' \sqsupseteq w$ and $p \in \mathcal{P}^{w'}_{\varrho}$.
    Hence we get $\card{\dom(\tau)} = 1 \leq p_j(d)$.
  \end{claimproof}

  \begin{definition}\label{def:Q-valid}
    Let an extension $(w', \varrho, \Delta) \sqsupseteq (w, \varrho, \Delta)$ and a $Q \subseteq \dom(A)$ be given.
    We say that $(w', \varrho, \Delta)$ is \emph{$Q$-valid} if it is valid and agrees with $A$ on $Q$.
  \end{definition}

  Recall that $\Delta' \coloneqq \Delta \cup \set*{j \mapsto d}$.
 It holds that $\ran(\Delta') \subseteq D$.
  \begin{claim}\label{claim:Q-valid-is-enough}
    Let $Q \coloneqq Q(F^A_j(0^d))$.
    It holds that $Q \subseteq \dom(A)$.
    For any $Q$-valid extension $(w', \varrho, \Delta) \sqsupseteq (w, \varrho, \Delta)$ the triple $(w', \varrho, \Delta')$ is also valid.
  \end{claim}
  \begin{claimproof}
    $Q \subseteq \dom(A)$, since $Q(F^A_j(0^d)) \subseteq \Sigma^{\leq p_j(d)} \overset{\text{(\ref{eq:transducer-time-bound-on-A})}}\subseteq \Sigma^{<s_{m+k+1}} = \dom(A)$.
    By Observation~\ref{obs:v1-v4-no-delta}, V\ref{V1}--\ref{V4} are satisfied for $(w', \varrho, \Delta')$, since they hold for $(w', \varrho, \Delta)$.
    Additionally we get that V\ref{V5-definite} and V\ref{V5-diagonalized} hold for $(w', \varrho, \Delta')$ and all $\hat{\jmath} \in \dom(\Delta) = \dom(\Delta') \setminus \set*{j}$, since they hold for $(w', \varrho, \Delta)$ and $\hat{\jmath}$.
    It remains to see that V\ref{V5-definite} and V\ref{V5-diagonalized} hold for $(w', \varrho, \Delta')$ and $j$.

    Since $(w', \varrho, \Delta)$ is $Q$-valid, we have $F^{w'}_j(0^d) \overset{\text{Obs.~\ref{obs:oracle-questions-deterministic}}}= F^A_j(0^d) \overset{(\ref{eq:transducer-queries-output})}\in Q(F^A_j(0^d)) = Q$.
    Because we defined the $F_j$ to be length-respecting, $\abs{F^{w'}_j(0^d)} = d$ and hence $A(F^{w'}_j(0^d)) = A_0(F^{w'}_j(0^d)) = 0$.
    Because $w'$ and $A$ agree on $Q$, it then holds that $w'(F^{w'}_j(0^d)) = 0$ thereby satisfying V\ref{V5-diagonalized}.
    From $Q \subseteq \dom(w')$ it furthermore follows that $F^{w'}_j(0^d)$ is definite and thus V\ref{V5-definite} is satisfied as well.
  \end{claimproof}

  \begin{claim}\label{claim:A-can-be-realised}
    Let $i\in \set*{0, \dots,k}$.
    For any $Q \subseteq \dom(A_i)$ with $\card{Q} \leq r_i(d)$ exists a $Q$-valid $(w', \varrho, \Delta) \sqsupseteq (w, \varrho, \Delta)$.
  \end{claim}
  Before we prove this claim, we first want to see that it implies Lemma~\ref{lem:diagonalization-always-possible}.
  In fact, we only need the case $i=k$.
  Observe that $Q(F_j^A(0^d)) \subseteq \dom(A_k)$ and $\card{Q(F_j^A(0^d))} \leq p_j(d) \leq r_k(d)$.
  Thus Claim~\ref{claim:A-can-be-realised} yields a $Q(F_j^A(0^d))$-valid $(w', \varrho, \Delta) \sqsupseteq (w, \varrho, \Delta)$.
  By Claim~\ref{claim:Q-valid-is-enough}, $(w', \varrho, \Delta')$ is also valid and thus by Claim~\ref{claim:delta-extension-safe} safe, which concludes the proof of Lemma~\ref{lem:diagonalization-always-possible}.
  It remains to prove Claim~\ref{claim:A-can-be-realised}, which is done by induction on $i$.
  \medskip
  
  For the base case $i=0$, assume that a $Q \subseteq \dom(A_0)$ with $\card{Q} \leq r_0(d)$ is given.
  Since we chose $d$ large enough s.t.\ $r_0(d) < 2^{\lceil \log^2{d} \rceil} = \card{\mathcal{S}_d}$, there exists a $u \in \mathcal{S}_d \setminus Q$.
  Because $(w, \varrho, \Delta)$ is safe, there exists a valid $(w', \varrho, \Delta) \sqsupseteq (w, \varrho, \Delta)$ with $w' \cap \Sigma^d = \set*{u}$.
  Consider an arbitrary $q\in Q$.
  If $\abs*{q} < d$, we get $w'(q) = w(q) = A(q)$.
  In case of $\abs*{q} = d$, we have $w'(q) = 0 = A_0(q) = A(q)$.
  Otherwise we have $s_{m + 1} > \abs*{q} > d > s_m$ and hence $\abs*{q} \notin S \cup D$.
  Since V\ref{V2} holds for $(w', \varrho, \Delta)$, it holds that $w'(q) = 0 = A(q)$.
  Therefore $w'$ and $A$ agree on $Q$, proving that $(w', \varrho, \Delta)$ is $Q$-valid.

  For the rest of the proof of Claim~\ref{claim:A-can-be-realised}, we will assume that it has been proven for all $\hat{\imath} \in \set*{0, \dots, i} \subsetneq \set*{0, \dots, k}$ and use this to prove the claim for $i+1$.
  For this let $Q \subseteq \dom(A_{i+1})$ with
  \begin{equation}
    \label{eq:Q-smol}
    \card{Q} \leq r_{i+1}(d)
  \end{equation}
  and let $\hat{Q} \subseteq Q$ be the set of $q\in Q$ defined via A\ref{A-no-forced-1} or A\ref{A-no-forced-0} for $A$.

  \begin{claim}\label{claim:free-are-easy}
    For every $u \in Q \setminus \hat{Q}$, there is a $\tau \in \mathcal{D}^w_{\varrho}(u)$ that agrees with $A$.
  \end{claim}
  \begin{claimproof}
    \begin{enumerate}[{Case }1:]
    \item $u \in \dom(w)$.
      Claim~\ref{claim:assurance-always-exists} ensures the existence of a $\tau \in \mathcal{D}^w_{\varrho}(u)$.
      Claim~\ref{claim:assurances-agree} ensures $\tau(v) = w(v) \overset{w \sqsubseteq A}= A(v)$ for all $v \in \dom(\tau)$.
    \item $u \in \dom(A_0) \setminus \dom(w)$.
      Because $\dom(A_0) \setminus \dom(w) = \Sigma^{< s_{m + 1}} \setminus \Sigma^{\leq s_m}$, it holds that $s_m < \abs*{u} < s_{m+1}$ and thus $u \notin \mathcal{R}_{\varrho}$.
      By Claim~\ref{claim:when-in-doubt-code-0} we obtain a valid $(w', \varrho, \Delta) \sqsupseteq (w, \varrho, \Delta)$ with $w'(u) = 0$.
      Let $\tau \in \mathcal{D}^{w'}_{\varrho}(u) \overset{\text{Claim~\ref{claim:assurances-of-extension-when-undefined}}} \subseteq \mathcal{D}^w_{\varrho}(u)$ be an assurance guaranteed by Claim~\ref{claim:assurance-always-exists}.
      It holds that
      \begin{equation*}
        \tau(u) \overset{\text{Claim~\ref{claim:assurances-agree}}}= w'(u) = 0 \overset{\text{Def.~\ref{def:standard-extension}}}= A_0(u) = A(u).
      \end{equation*}
      From Claim~\ref{claim:only-codewords-have-dependencies} we obtain $\dom(\tau) = \set*{u}$ and thus $\tau$ agrees with $A$.
    \item $A(u)$ is defined with A\ref{A-free}.
      By definition there exists a $\tau \in \mathcal{D}^w_{\varrho}(u)$ that agrees with $A$.
    \item $A(u)$ is defined via A\ref{A-no-codeword} and thus $u \notin \mathcal{R}_{\varrho}$.
      By Claim~\ref{claim:when-in-doubt-code-0} we obtain a valid $(w', \varrho, \Delta) \sqsupseteq (w, \varrho, \Delta)$ with $w'(u) = 0$.
      Let $\tau \in \mathcal{D}^{w'}_{\varrho}(u) \overset{\text{Claim~\ref{claim:assurances-of-extension-when-undefined}}} \subseteq \mathcal{D}^w_{\varrho}(u)$ be an assurance guaranteed by Claim~\ref{claim:assurance-always-exists}.
      It holds that
      \begin{equation*}
        \tau(u) \overset{\text{Claim~\ref{claim:assurances-agree}}}= w'(u) = 0 \overset{\text{A\ref{A-no-codeword}}}= A(u).
      \end{equation*}
      From Claim~\ref{claim:only-codewords-have-dependencies} we obtain $\dom(\tau) = \set*{u}$ and thus $\tau$ agrees with $A$.
    \end{enumerate}
  \end{claimproof}

  \begin{claim}\label{claim:secure-choice}
    For every $q \in Q$ at least one of the following statements hold:
    \begin{enumerate}[(a)]
    \item\label{item:secure-choice-no-L} There is no $L \subseteq \dom(A_i)$ of size $\card{L} \leq \frac{r_i(d)}{2}$ s.t.\ for all $L$-valid $(w', \varrho, \Delta) \sqsupseteq (w, \varrho, \Delta)$ it holds that $w'(q) = 0$.
    \item\label{item:secure-choice-no-R} There is no $R \subseteq \dom(A_i)$ of size $\card{R} \leq \frac{r_i(d)}{2}$ s.t.\ for all $R$-valid $(w', \varrho, \Delta) \sqsupseteq (w, \varrho, \Delta)$ it holds that $w'(q) = 1$.
    \end{enumerate}
  \end{claim}
  \begin{claimproof}
    Assume towards contradiction that both statements fail and thus the sets $L$ and $R$ exist.
    We get $L \cup R\subseteq \dom(A_i)$ and $\card{L \cup R} \leq r_i(d)$.
    By the induction hypothesis of the proof of Claim~\ref{claim:A-can-be-realised}, there then is an $(L \cup R)$-valid $(w', \varrho, \Delta) \sqsupseteq (w, \varrho, \Delta)$.
    Since $(w', \varrho, \Delta)$ is both $R$- and $L$-valid, it follows from $\neg\text{(\ref{item:secure-choice-no-L})}$ that $w'(q) = 0$ and from $\neg\text{(\ref{item:secure-choice-no-R})}$ that $w'(q) = 1$, a contradiction.
  \end{claimproof}

  \begin{claim}\label{claim:w-q-valid}
    For every $W \subseteq \dom(A_i)$ of size $\card{W} \leq \frac{r_i(d)}{2}$ and $q\in \hat{Q}$, there is a $W\cup \set*{q}$-valid $(w', \varrho, \Delta) \sqsupseteq (w, \varrho, \Delta)$.
  \end{claim}
  \begin{claimproof}
    Assume $A(q)=0$.
    Then we defined $A(q)$ via A\ref{A-no-forced-1}, and thus for every $W \subseteq \dom(A_i)$ of size $\card{W} \leq \frac{r_i(d)}{2}$, there is a $W$-valid $(w', \varrho, \Delta) \sqsupseteq (w, \varrho, \Delta)$ with $w'(q) = 0 = A(q)$.
    Hence, this extension is also $W \cup \set*{q}$-valid.

    Otherwise we have $A(q) = 1$ and thus the condition for A\ref{A-no-forced-1} was not satisfied.
    Hence there is an $R \subseteq \dom(A_i)$ of size $\card{R} \leq \frac{r_i(d)}{2}$ s.t.\ for all $R$-valid $(w', \varrho, \Delta) \sqsupseteq (w, \varrho, \Delta)$ it holds that $w'(q) = 1$.
    Therefore $\text{(\ref{item:secure-choice-no-R})}$ does not hold and by Claim~\ref{claim:secure-choice} $\text{(\ref{item:secure-choice-no-L})}$ holds; and thus for every $W \subseteq \dom(A_i)$ of size $\card{W} \leq \frac{r_i(d)}{2}$ there is a $W$-valid $(w', \varrho, \Delta) \sqsupseteq (w, \varrho, \Delta)$ with $w'(q) = 1 = A(q)$.
    Hence this extension is also $W\cup \set*{q}$-valid.
  \end{claimproof}

  \begin{claim}\label{claim:many-deps-few-disagreements}
    For every $q \in \hat{Q}$, there exists $T_q \subseteq \mathcal{D}^w_{\varrho}(q)$ such that $\card{T_q} \geq \frac{r_i(d)}{2p_j(d)}$, $\tau(q) = A(q)$ for every $\tau \in T_q$, and for any $u \in \Sigma^{*}$ it holds that
    \begin{equation*}
      \card{\set*{\tau \in T_q \mid u \in \dom(\tau) \land \tau(u) \neq A(u)}} \leq 1.
    \end{equation*}
  \end{claim}
  \begin{claimproof}
    We construct the elements of $T_q$ iteratively.
    \begin{lstlisting}[
      ,label=lst:computing-conflict-free
      ,mathescape=true
      ,backgroundcolor=\color{white}
      ,numbers=left
      ,abovecaptionskip=-\medskipamount
      ,escapechar=?
      ]
Let $W_0 = \emptyset$.
For $\ell = 1$ to $\frac{r_i(d)}{2p_j(d)}$:
  Choose the quasi-lex. minimal $W_{\ell-1} \cup \set{q}$-valid $(w', \varrho, \Delta) \sqsupseteq (w, \varrho, \Delta)$. ?\label{lst:many-deps-extension}?
  Choose $\tau_{\ell} \in \mathcal{D}^{w'}_{\varrho}(q)$ lex. minimal. ?\label{lst:many-deps-tau}?
  $W_\ell \coloneqq W_{\ell - 1} \cup \dom(\tau_\ell)$.?\label{lst:many-deps-W}?
Return $T_q \coloneqq \set*{\tau_{\ell} \mid 1 \leq \ell \leq \frac{r_i(d)}{2p_j(d)}}$.
    \end{lstlisting}
    The choices in lines~\ref{lst:many-deps-extension} and \ref{lst:many-deps-tau} are always possible.
    To see this, we first observe that $\card{W_{\ell}} \leq \ell \cdot p_j(d)$ since we have $\card{W_0} = 0$ and then by induction
    \begin{equation*}
      \card{W_{\ell+1}} \leq \card{W_{\ell}} + \card{\dom(\tau_{\ell+1})} \overset{\text{Claim \ref{claim:assurances-bound-by-query-machine-time}}}\leq \card{W_{\ell}} + p_j(d) \overset{\text{(IH)}}\leq \ell \cdot p_j(d) + p_j(d),
    \end{equation*}
    because by Claim~\ref{claim:assurances-of-extension-when-undefined} we have $\mathcal{D}^{w'}_{\varrho}(q) \subseteq \mathcal{D}^w_{\varrho}(q)$.
    Because $\ell \leq \frac{r_i(d)}{2p_j(d)}$, we consequently have $\card{W_{\ell-1}} \leq \ell \cdot p_j(d) \leq \frac{r_i(d)}{2}$ in line~\ref{lst:many-deps-extension}.
    We argue that each $v \in W_{\ell-1} \setminus \set*{q}$ belongs to $\dom(A_i)$.
    From
    \begin{equation*}
      W_{\ell - 1} =  \bigcup_{i=1}^{\ell-1}\dom(\tau_i),
    \end{equation*}
    it follows that $v \in \dom(\tau)$ for some $\tau \in \mathcal{D}^w_{\varrho}(q)$ and thus by Claim~\ref{claim:reachable-are-smaller} it holds that $\abs*{v} < \abs*{q} \leq s_{m + i + 1}$ and hence $v \in \dom(A_i)$.
    Therefore, $W_{\ell-1} \setminus \set*{q} \subseteq \dom(A_i)$ and hence we can apply Claim~\ref{claim:w-q-valid} to get a $W_{\ell-1} \cup \set*{q}$-valid $(w', \varrho, \Delta) \sqsupseteq  (w, \varrho, \Delta)$. This shows that the choice in line~\ref{lst:many-deps-extension} is possible.
    Then $\mathcal{D}^{w'}_{\varrho}(q) \neq \emptyset$ by Claim~\ref{claim:assurance-always-exists},  showing that the choice in line~\ref{lst:many-deps-tau} is possible.
    Moreover, for any $\tau \in \mathcal{D}^{w'}_{\varrho}(q)$ it must hold that $\tau(q) = w'(q) = A(q)$.
    By Claim~\ref{claim:assurances-of-extension-when-undefined} we get $\mathcal{D}^{w'}_{\varrho}(q) \subseteq \mathcal{D}^w_{\varrho}(q)$ and thus $\tau \in \mathcal{D}^w_{\varrho}(q)$.
    This shows $T_q \subseteq \mathcal{D}^w_{\varrho}(q)$  s.t.\ $\tau(q) = A(q)$ for all $\tau \in T_q$.

    Let a $\tau_{\ell}$ be given.
    We ensure $\dom(\tau_{\ell}) \subseteq W_{\ell}$ in line~\ref{lst:many-deps-W} and thus only consider $\dom(\tau_{\ell})$-valid extensions $w''$ in later iterations.
    Since $q \in \hat{Q}$, we did not define $A(q)$ via A\ref{A-free}.
    Hence there is a $u\in \dom(\tau_{\ell})$ s.t.\ $\tau_{\ell}(u) \neq A(u)$.
    However any $\dom(\tau_{\ell})$-valid $(w'', \varrho, \Delta)$ must have $w''(u) = A(u)$ and hence $\tau_{\ell} \notin \mathcal{D}^{w''}_{\varrho}(q)$.
    From this it follows that the selected assurances are pairwise different and hence $\card{T_q} = \frac{r_i(d)}{2p_j(d)}$.

    Lastly, let $u \in \Sigma^{*}$. If $u \notin \dom(\tau_{\ell})$ for all $1 \leq \ell \leq \frac{r_i(d)}{2\cdot p_j(d)}$, it holds that
    \begin{equation*}
      \card{\set*{\tau \in T_q \mid u \in \dom(\tau) \land \tau(u) \neq A(u)}} = 0.
    \end{equation*}
    Otherwise let $\ell$ be minimal s.t.\ $u \in \dom(\tau_{\ell})$.
    For all $\hat{\ell} > \ell$ it holds that $\dom(\tau_{\ell}) \subseteq W_{\ell} \subseteq W_{\hat{\ell} - 1}$ and thus we chose a $\dom(\tau_{\ell})$-valid $(w', \varrho, \Delta)$ in iteration $\hat{\ell}$.
    Therefore we obtain $\tau_{\hat{\ell}}(u) = w'(u) = A(u)$, because $\tau_{\hat{\ell}} \in \mathcal{D}^{w'}_{\varrho}(q)$.
    It follows that
    \begin{equation*}
      \card{\set*{\tau \in T_q \mid u \in \dom(\tau) \land \tau(u) \neq A(u)}} = 1.
    \end{equation*}
  \end{claimproof}
  We choose sets $T_q$ for all $q\in \hat{Q}$ according to Claim~\ref{claim:many-deps-few-disagreements}.
  For every $q \in Q \setminus \hat{Q}$ let $\tau_q \in \mathcal{D}^w_{\varrho}(q)$ be the assurance guaranteed by Claim~\ref{claim:free-are-easy}.
  Define $W \coloneqq \bigcup_{q\in Q\setminus \hat{Q}} \dom(\tau_q)$.
  \begin{claim}\label{claim:no-disagreements-with-free}
    For every $q \in \hat{Q}$ there is a  $T'_q \subseteq T_q$ such that $\card{T'_q} = 12 \cdot p_j(d) \cdot r_{i+1}(d)$ and every $\tau \in T'_q$ agrees with $A$ on $W$.
  \end{claim}
  \begin{claimproof}
    \begin{align*}
      \card{W} &\leq \sum_{q \in Q\setminus \hat{Q}} \card{\dom(\tau_q)}\\
      \overset{\text{Claim~\ref{claim:assurances-bound-by-query-machine-time}}}&\leq \sum_{q \in Q\setminus \hat{Q}} p_j(d)\\
               &\leq r_{i+1}(d) \cdot p_j(d)
    \end{align*}
    where the last inequality follows from $\card{Q} \leq r_{i+1}(d)$.

    We can bound the number of $\tau\in T_q$ that disagree with $A$ on some $v\in W$ with
    \begin{align*}
      &\phantom{\leq b}\card{\set*{\tau \in T_q \mid \exists v \in W \cap \dom(\tau) \colon \tau(v) \neq A(v)}} \\
      &\leq \sum_{v\in W} \card{\set*{\tau \in T_q \mid v \in \dom(\tau) \land \tau(v) \neq A(v)}} \\
      \overset{\text{Claim~\ref{claim:many-deps-few-disagreements}}}&\leq \sum_{v\in W} 1 = \card{W},
    \end{align*}
    and thus there is a subset $T'_q \subseteq T_q$ with $\card{T'_q} \geq \card{T_q} - \card{W}$ such that any $\tau \in T'_q$ and $A$ agree on $W$.
    From Observation~\ref{obs:r-grows-downward} we get $r_i(d) = 26 \cdot (p_j(d))^2 \cdot r_{i+1}(d)$ and hence
    \begin{equation*}
      \frac{r_i(d)}{2p_j(d)} = 13 \cdot p_j(d) \cdot r_{i+1}(d).
    \end{equation*}
    It then follows that
    \begin{equation*}
      \card{T'_q} \geq \frac{r_i(d)}{2p_j(d)} - r_{i+1}(d) \cdot p_j(d) = 13 \cdot p_j(d) \cdot r_{i+1}(d) - r_{i+1}(d) \cdot p_j(d) = 12 \cdot p_j(d) \cdot r_{i+1}(d).
    \end{equation*}
    By pruning the set, we can reach equality.
  \end{claimproof}
  Let $T'_q$ for all $q \in \hat{Q}$ be given according to Claim~\ref{claim:no-disagreements-with-free}.
  \begin{claim}\label{claim:deps-for-Q-hat-agree}
    There is a selection of $\tau_q \in T'_q$ for $q \in \hat{Q}$ that pairwise agree.
  \end{claim}
  \begin{claimproof}
    We consider the conflict graph $(V, E) \coloneqq \Gamma(\bigcup_{q \in \hat{Q}} T'_q)$ defined in Definition~\ref{def:conflict-graph} and will bound the average degree to invoke Lemma~\ref{glock22}.
    More precisely, we bound the conflicts between $T'_q \text{ and } T'_g$ for $q, g \in \hat{Q}$ by $(\card{T'_q} + \card{T'_g}) \cdot p_j(d)$ as follows.

    By Claim~\ref{claim:many-deps-few-disagreements}, for $\hat{\jmath} \in \set*{q,g}$ and every $u\in \Sigma^{*}$ it holds that $T'_{\hat{\jmath}} \subseteq T_{\hat{\jmath}}$ and thus
    \begin{equation}
      \label{eq:few-non-standard}
      \card{\set*{\tau \in T'_{\hat{\jmath}} \mid u \in \dom(\tau) \land \tau(u) \neq A(u)}} \leq 1.
    \end{equation}
    By Definition~\ref{def:conflict-graph}, for every $e = \set*{\tau_1, \tau_2} \in E$ there is a $u \in \Sigma^{*}$ s.t.\ $\tau_1(u) \neq \tau_2(u)$.
    We will denote the lexicographically minimal such witness of disagreement for edge $e$ as $u_e$.
    It must either hold that $A(u_e) = \tau_1(u_e) \neq \tau_2(u_e)$ or $\tau_1(u_e) \neq \tau_2(u_e) = A(u_e)$.
    We define $U \coloneqq \set*{(\tau, u) \mid \tau \in T'_q \cup T'_g \land u \in \dom(\tau)}$ and bound the size of $U$ via
    \begin{equation*}
      \card{U} \leq \sum_{\tau \in T'_q \cup T'_g} \card{\dom(\tau)} \overset{\text{Claim~\ref{claim:assurances-bound-by-query-machine-time}}}\leq \sum_{\tau \in T'_q \cup T'_g} p_j(d) \leq (\card{T'_q} + \card{T'_g}) \cdot p_j(d).
    \end{equation*}
    Now define the function $f\colon E \cap \set*{\set*{\tau_q, \tau_g} \mid \tau_q \in T'_q \land \tau_g \in T'_g} \to U$ with
    \begin{equation*}
      f(e) \coloneqq
      \begin{cases}
        (\tau_1, u_e) & \text{if } \tau_1(u_e) = A(u_e) \\
        (\tau_2, u_e) & \text{otherwise},
      \end{cases}
    \end{equation*}
    where $e = \set*{\tau_1, \tau_2}$.
    The choice of $u_e$ is unique by minimality and due to $\tau_1(u_e) \neq \tau_2(u_e)$ exactly one of the statements $\tau_q(u_e) = A(u_e)$ and $\tau_g(u_e) = A(u_e)$ is true.
    Hence $f$ is well-defined. 

    Assume that $f(e) = f(e') = \set{\tau, u}$ for edges $e, e' \in E$.
    By Claim~\ref{claim:reachable-are-smaller} there is a unique $x = \max \dom(\tau)$ such that $\tau \in \mathcal{D}^{w}_{\varrho}(x)$.
    W.l.o.g.\ $q = \max \dom(\tau)$ and hence $g \neq \max \dom(\tau)$.
    We then get
    \begin{equation*}
      e = \set*{\tau, \tau_1},~ e' = \set*{\tau, \tau_2}
    \end{equation*}
    for $\tau_1, \tau_2 \in T'_g$.
    Due to $\tau(u) = A(u)$ we get $\tau_1(u) = \tau_2(u) \neq A(u)$.
    However, it follows from equation (\ref{eq:few-non-standard}) that $\tau_1$ and $\tau_2$ cannot be different and thus $e = e'$.
    Therefore $f$ is injective, proving that there are at most $\card{U}$ edges between the sets $T'_q$ and $T'_g$.

    The average degree $\bar{d}(T'_q)$ for a $q \in \hat{Q}$ can thus be estimated by
    \begin{align*}
      \bar{d}(T'_q) &\leq \frac{1}{\card{T'_q}}\sum_{g \in \hat{Q}\setminus \set*{q}} \Card{E \cap \set*{\set*{\tau_q, \tau_g} \mid \tau_q \in T'_q \land \tau_g \in T'_g}} \\
                    \overset{\text{Claim~\ref{claim:no-disagreements-with-free}}}&\leq \frac{1}{\card{T'_q}}\sum_{g \in \hat{Q}\setminus \set*{q}} (\card{T'_q} + \card{T'_g}) \cdot p_j(d) \\
                    &= \frac{1}{\card{T'_q}}\sum_{g \in \hat{Q}\setminus \set*{q}} 2\cdot\card{T'_q} \cdot p_j(d) \\
                    &\leq \card{\hat{Q}} \cdot 2 \cdot p_j(d) \\
                    &\leq \card{Q} \cdot 2 \cdot p_j(d) \\
                    &\leq 2 \cdot r_{i+1}(d) \cdot p_j(d) \\
                    \overset{\text{Claim~\ref{claim:no-disagreements-with-free}}}&= \frac{\card{T'_q}}{6}.
    \end{align*}
    Thus we satisfy the condition to apply Lemma~\ref{glock22} for $\Gamma(\bigcup_{q \in \hat{Q}} T'_q)$ with $M = \frac{\card{T'_q}}{6} = 2\cdot p_j(d) r_{i+1}(d)$ and get pairwise agreeing $\tau_q$ for $q \in \hat{Q}$.
  \end{claimproof}
  Recall that $\tau_q$ for $q \in Q \setminus \hat{Q}$ was already defined.
  Now we also define $\tau_q$ for all $q \in \hat{Q}$ via Claim~\ref{claim:deps-for-Q-hat-agree}.
  \begin{claim}\label{claim:assurances-agree-pairwise}
    Let $q,q' \in Q$. Then $\tau_q$ and $\tau_{q'}$ agree.
  \end{claim}
  \begin{claimproof}
    \begin{enumerate}[{Case }1:]
    \item $q, q' \in \hat{Q}$. Then $\tau_q$ and $\tau_{q'}$ agree due to the previous Claim~\ref{claim:deps-for-Q-hat-agree}.
    \item $q, q' \in Q \setminus \hat{Q}$. Then $\tau_q$ and $\tau_{q'}$ both agree with $A$.
      Thus for every $v \in \dom(\tau_q) \cap \dom(\tau_{q'})$ it holds that $\tau_q(v) = A(v) = \tau_{q'}(v)$.
    \item  $q \in \hat{Q}$ and $q' \in Q \setminus \hat{Q}$. Let $v \in \dom(\tau_q) \cap \dom(\tau_{q'})$.
      Then we have $v \in W$ and by Claim~\ref{claim:no-disagreements-with-free}, $\tau_q$ agrees with $A$ on $W$.
      Hence it holds that $\tau_q(v) = A(v) = \tau_{q'}(v)$.
    \end{enumerate}
  \end{claimproof}
  We can therefore define a function $\mathcal{T} \colon \Sigma^{*} \to \Sigma$ with $\mathcal{T} \coloneqq \bigcup_{q \in Q} \tau_q$ and it remains to show that there is a valid $(w', \varrho, \Delta) \sqsupseteq (w, \varrho, \Delta)$ that agrees with $\mathcal{T}$.
  \begin{claim}\label{claim:T-and-Q-agree-on-A}
    $\mathcal{T}$ and $A$ agree on $Q$.
  \end{claim}
  \begin{claimproof}
    Let $q \in Q$.
    By choice of $\tau_q$ in Claim~\ref{claim:free-are-easy} or \ref{claim:deps-for-Q-hat-agree} it follows that $\tau_q(q) = A(q)$.
  \end{claimproof}
  
  \begin{claim}\label{claim:extendable-consistent-to-T}
    Let $(w', \varrho, \Delta) \sqsupseteq (w, \varrho, \Delta)$ be valid s.t.\ $\mathcal{T}$ and $w'$ agree.
    Then there is a valid $(w'', \varrho, \Delta) \sqsupsetneq (w', \varrho, \Delta)$ s.t.\ $w''$ agrees with $\mathcal{T}$.
  \end{claim}
  \begin{claimproof}
    Let $\dom(w') = \Sigma^{\leq s_{\ell}}$ for $\ell \in \N$.
    Recall that $d \coloneqq \abs*{\abs*{w}} = d_m$ and $\ell > m$.
    Due to
    \begin{align*}
      \card{\mathcal{S}_{d_{\ell}}} &\geq \card{\mathcal{S}_d}\\
      \overset{(\ref{eq:r0-less-searchspace})}&> r_0(d)\\
      \overset{(\ref{eq:ri-falls-quadratic-in-i})}&\geq r_1(d) \cdot p_j(d)
      \geq r_{i+1}(d) \cdot p_j(d)\\
      \overset{(\ref{eq:Q-smol})}&\geq \card{Q} \cdot p_j(d)\\
      \overset{\text{Claim~\ref{claim:assurances-bound-by-query-machine-time}}}&\geq \sum_{q \in Q} \card{\dom(\tau_q)}
      \geq \card{\dom(\mathcal{T})},
    \end{align*}
    there exists a $u \in \mathcal{S}_{d_{\ell}} \setminus \dom(\mathcal{T})$.
    Additionally let $W^+ \coloneqq \set*{u \in \Sigma^{d_{\ell}} \mid \mathcal{T}(u) = 1}$.
    Since $(w, \varrho, \Delta)$ is safe and $(w', \varrho, \Delta) \sqsupseteq (w, \varrho, \Delta)$ valid, there is $\tilde{w} \sqsupsetneq w'$ s.t.\ $(\tilde{w}, \varrho, \Delta)$ is valid, $\dom(\tilde{w}) = \Sigma^{\leq s_{\ell+1}}$, and $\tilde{w} \cap \Sigma^{d_{\ell}} = W^+ \cup \set*{u} $.

    Define $w''$ s.t.\ $\dom(w'') = \dom(\tilde{w})$ and
    \begin{equation*}
      w''(v) \coloneqq
      \begin{cases}
        \mathcal{T}(v) & \text{if } v \in \dom(\mathcal{T})\\
        \tilde{w}(v) & \text{otherwise.}
      \end{cases}
    \end{equation*}
    By definition $w''$ and $\mathcal{T}$ agree.
    We argue, that $\mathcal{T}$ and $\tilde{w}$, and therefore $w''$ and $\tilde{w}$, agree on $\Sigma^{< s_{\ell + 1}}$.
    Let $v \in \dom(\mathcal{T}) \cap \dom(\tilde{w})$ with $\abs*{v} < s_{\ell + 1}$.
    \begin{enumerate}[{Case }1:]
    \item $v \in \dom(w')$.
      Because $w'$ and $\mathcal{T}$ agree, we obtain $w''(v) = \mathcal{T}(v) = w'(v) \overset{\tilde{w} \sqsupseteq w'}= \tilde{w}(v)$.
    \item $v \in \Sigma^{d_{\ell}}$.
      Then the following implications hold:
      \begin{align*}
        w''(v) &= 1 \Rightarrow \mathcal{T}(v) = 1 \Rightarrow v \in W^+ \Rightarrow \tilde{w}(v) = 1,\\
        w''(v) &= 0 \Rightarrow \mathcal{T}(v) = 0  \Rightarrow v \notin W^+ \cup \set*{u} \Rightarrow \tilde{w}(v)=0.
      \end{align*}
    \item $v \in \Sigma^{< s_{\ell + 1}} \setminus \Sigma^{\leq d_{\ell}}$. Then $\abs*{v} \notin S \cup D$ and by V\ref{V2} $\tilde{w}(v) = 0$.
      By Claim~\ref{claim:deps-irrelevant-lengths-to-zero} we obtain $\mathcal{T}(v) = 0$.
    \end{enumerate}

    We now argue that $(w'', \varrho, \Delta)$ is valid by applying Claim~\ref{claim:honest-modification-remains-valid}.
    Let $v \in \Sigma^{s_{\ell + 1}}$ with $w''(v) \neq \tilde{w}(v)$.
    Hence $v \in \dom(\mathcal{T})$ and therefore $v \in \dom(\tau_q)$ for some $q \in Q$.
    If $v \notin \mathcal{R}_{\varrho}$, one of V\ref{H1}--\ref{H3} hold for $(w'', \varrho, \Delta)$ and $v$.
    Otherwise $v \in \mathcal{R}_{\varrho}$.
    Since $\tau_q \in \mathcal{D}^w_{\varrho}(q)$ and $q \notin \dom(w)$, by Definition~\ref{def:assurances} there exists a valid $(\hat{w}, \varrho, \Delta) \sqsupseteq (w, \varrho, \Delta)$ s.t.\ $q \in \dom(\hat{w})$ $\tau_q \in \mathcal{D}^{\hat{w}}_{\varrho}(q)$.
    Again by Definition~\ref{def:assurances}, there exists $p\in \mathcal{P}^{\hat{w}}_{\varrho}$ such that $\tau_q \colon R^{\hat{w}}_p(q) \to \Sigma$ with $\tau_{q}(v') = \hat{w}(v')$ for all $v' \in \dom(\tau_q)$.
    Hence $\tau_q$ agrees with $\hat{w}$ on $\dom(\tau_q)$.
    Since $\mathcal{T} \sqsupseteq \tau_q$ agrees with $w''$, we obtain that $w''$ and $\hat{w}$ agree on $\dom(\tau_q)$.
    In particular they agree on $Q^{\hat{w}}_{p(v)}(v)$ by Definition~\ref{def:dependency-graph} and because $v \in \mathcal{R}_{\varrho}$.
    Therefore, from $p(v) \in \alpha^{\hat{w}}(v)$ and Observation~\ref{obs:oracle-questions-nondeterministic} it follows that $p(v) \in \alpha^{w''}(v)$ and thus $p(v)(0) \in \beta^{w''}(v)$.
    Hence
    \begin{equation*}
      w''(v) = \tau_q(v) = \hat{w}(v) = p(v)(0) \in \beta^{w''}(v)
    \end{equation*}
    where the last equality follows from $p\in \mathcal{P}^{\hat{w}}_{\varrho}$ (cf. Definition~\ref{def:path-selectors}),
    and thus V\ref{H4} holds for $(w'', \varrho, \Delta)$ and $v$.
    Because by Claim~\ref{claim:honest-modification-remains-valid} $(w'', \varrho, \Delta)$ is valid and $w'' \sqsupseteq w$, this finishes the proof of Claim~\ref{claim:extendable-consistent-to-T}.
  \end{claimproof}

  \begin{claimproof}[Proof of Claim~\ref{claim:A-can-be-realised}]
    Observe that by Claim~\ref{claim:assurances-agree} $w$ agrees with $\tau_q$ for all $q\in Q$ and thus with $\mathcal{T}$.
    Thus we get a valid $(w', \varrho, \Delta)$ such that $w'$ agrees with $\mathcal{T}$ and $Q \subseteq \dom(w')$ by repeating Claim~\ref{claim:extendable-consistent-to-T}.
    Thus by Claim~\ref{claim:T-and-Q-agree-on-A}, we have $w'(q) = \mathcal{T}(q) = A(q)$ for every $q \in Q$, proving that $w'$ is $Q$-valid.
    This concludes the proof of Claim~\ref{claim:A-can-be-realised} and hence also the proof of Lemma~\ref{lem:diagonalization-always-possible}.
  \end{claimproof}
\end{proof}

\paragraph*{Properties of $O$}
\begin{proof}[Proof of Theorem~\ref{thm:main-oracle}]
  \begin{claim}
    \hQ{} does not hold relative to $O$.
  \end{claim}
  \begin{claimproof}
    By Claims~\ref{claim:Sc-in-TFNPp} and \ref{claim:Sc-not-FP} it follows that $\mathcal{S}'^O \in \TFNP{}'^O \setminus \FP{}^O$.
  \end{claimproof}

  \begin{claim}
    \hQp{} holds relative to $O$.
  \end{claim}
  \begin{claimproof}
    Let $j\in \N^+$ with $L(N^O_j) = \Sigma^{*}$ and consider $(w_{j+1}, \varrho_{j+1}, \Delta_{j+1})$.
    If $\varrho_{j+1}(j) = \bot$, then the triple was defined according to Claim~\ref{claim:breaking-promises}.
    Hence $L(N^{w'}_j) \neq \Sigma^{*}$ for any $w' \sqsupseteq w_{j+1}$ and thus also for $O \sqsupseteq w_{j+1}$, which contradicts the assumption.
    Thus $\varrho_{j+1}(j)$ is defined.

    Let $x \in \Sigma^{*}$ be given such that $\abs*{\code_j(x)} \geq \varrho_{j+1}(j)$.
    Choose $\hat{\jmath}$ sufficiently large such that $\hat{\jmath} \geq j+1$ and $\code_j(x) \in \dom(w_{\hat{\jmath}})$.
    Because $\code_j(x) \in C$, $j \in \dom(\varrho_{\hat{\jmath}})$, and $\abs*{\code_j(x)} \geq \varrho_{\hat{\jmath}}(j)$, none of V\ref{H1}--\ref{H3} can hold for $(w_{\hat{\jmath}}, \varrho_{\hat{\jmath}}, \Delta_{\hat{\jmath}})$, hence V\ref{H4} must hold for $(w_{\hat{\jmath}}, \varrho_{\hat{\jmath}}, \Delta_{\hat{\jmath}})$ and $\code_j(x)$.
    This yields $w_{\hat{\jmath}}(\code_j(x)) \in \beta^{w_{\hat{\jmath}}}(j, x)$.

    Since $N^{w_{\hat{\jmath}}}_j(x)$ is definite, we have $\alpha^O(j, x) = \alpha^{w_{\hat{\jmath}}}(j,x)$ by Observation~\ref{obs:oracle-questions-nondeterministic} and hence $\beta^O(j,x) = \beta^{w_{\hat{\jmath}}}(j,x)$.
    From $O \sqsupseteq w_{\hat{\jmath}}$, it then follows that
    \begin{equation}
      \label{eq:oracle-is-honest}
      O(\code_j(x)) = w_{\hat{\jmath}}(\code_j(x)) \in \beta^{w_{\hat{\jmath}}}(j, x) = \beta^O(j,x).
    \end{equation}

    For $j \in \N^+$, we have proven in Claim~\ref{claim:codeword-polytime-computable} that $\code_j$ is polynomial-time computable.
    For a given $x \in \Sigma^{*}$, a polynomial-time transducer can therefore query $O$ for $\code_j(x)$.
    By equation (\ref{eq:oracle-is-honest}) this query is a first bit of an accepting path of $N^O_j(x)$ if $x$ is sufficiently large ($\abs*{x} \geq \varrho_{j+1}(j)$).
    Hence there exists a deterministic polynomial-time transducer with a finite lookup table for $\Sigma^{< \varrho_{j+1}(j)}$ that outputs the first bit of an accepting path of $N_j$ for any given input.
  \end{claimproof}
\end{proof}

\begin{corollary}
  Relative to the oracle constructed in Theorem~\ref{thm:main-oracle}, all of the following statements hold:
  \begin{itemize}
  \item $\neg \hQ{}$, i.e., \TFNP{} contains problems not solvable in polynomial time.
  \item $\hQp{}$, i.e., for all problems in \TFNP{} we can compute the first bit of a solution in polynomial time.
  \item For all problems in \TFNP{} we can compute the first $\Oh(1)$ bits of a solution in polynomial time.
  \item \TFNP{} contains problems for which the first $\log^2{n}$ bits of a solution cannot be computed in polynomial time.
  \item $\P = \NP \cap \coNP$.
  \item There are no one-way permutations.
  \end{itemize}
\end{corollary}

\bibliography{Literatursammlung}
\end{document}